\documentclass[aps,prb,twocolumn,superscriptaddress,nofootinbib,floatfix]{revtex4-2}
\usepackage{amsmath,amssymb,bm,graphicx}
\usepackage[T1]{fontenc}
\usepackage{xcolor}
\usepackage[colorlinks=true,linkcolor=blue,citecolor=blue,urlcolor=blue]{hyperref}
\usepackage{cleveref}
\crefname{equation}{Eq.}{Eqs.}
\crefname{figure}{Fig.}{Figs.}
\Crefname{figure}{Fig.}{Figs.}
\crefname{table}{Table}{Tables}
\Crefname{table}{Table}{Tables}
\crefname{appendix}{Appendix}{Appendices}
\Crefname{appendix}{Appendix}{Appendices}

\newcommand{\rr}{\mathbf r}
\newcommand{\uu}{\mathbf u}
\newcommand{\G}{\mathbf G}
\newcommand{\F}{\mathbf F}
\newcommand{\aaa}{\mathbf a}
\newcommand{\cmd}[1]{\texttt{#1}}

\begin{document}
\nocite{apsrev42Control}

\title{fix substrate: any periodic or quasiperiodic landscape for particles in LAMMPS}

\author{Andrea Silva}
\affiliation{CNR-IOM, Consiglio Nazionale delle Ricerche -- Istituto Officina dei Materiali, Trieste, Italy}
\affiliation{SISSA, International School for Advanced Studies, Trieste, Italy}

\begin{abstract}
Friction, epitaxy and colloidal physics often involve a layer of particles on a rigid periodic or quasiperiodic substrate, which acts as a two-dimensional one-body potential $V(x,y)$.
LAMMPS has no dedicated command for it.
We describe \cmd{fix substrate}, which adds $V$, its forces, and its global and per-atom energies to any group of atoms.
Four styles cover arbitrary plane-wave sums (including quasicrystals, with square and triangular shorthands) and Gaussian wells on any lattice with a basis.
The fix works in dynamics and minimization, needs no communication, and costs about 17\,ns per plane wave, atom and step, ten times less than atom-style variables.
Applications reproduce the Aubry transition of chains and nanohighways, the directional lubricity of rigid and deformable flakes, Novaco--McTague epitaxy on periodic and quasiperiodic substrates, the hop of a pinned layer by nudged elastic bands, and the ordering of colloids in quasiperiodic light fields.
\end{abstract}

\maketitle

%=====================================================================================================================
\section{Introduction}\label{sec:intro}
%=====================================================================================================================
A rigid crystal surface seen by an adsorbed layer is, to a good approximation, a periodic potential energy landscape.
The approximation is the starting point of the Frenkel--Kontorova (FK) and Prandtl--Tomlinson models of friction~\cite{braun2004,prandtl1928,tomlinson1929,vanossi2013}, of the theory of orientational epitaxy~\cite{nm1977}, and of the Aubry transition between a freely sliding (superlubric) and a pinned incommensurate layer~\cite{aubry1983,peyrard1983,shinjo1993,hod2018}.
It is not only a model: colloids in optical lattices~\cite{bohlein2012,brazda2018} and in quasiperiodic light fields~\cite{mikhael2008,mikhael2010}, and ions in optical potentials~\cite{bylinskii2016}, realise it exactly, and simulations of these experiments use it directly~\cite{vanossi2012,mandelli2015prb,mandelli2015prl,mandelli2017,cao2022,panizon2023,han2026}.
The same picture underlies the friction and twisting of incommensurate van der Waals heterostructures~\cite{liao2022,silva2024}.
A rigid substrate is more than a toy model.
Two elastic bodies in contact map onto a single body of effective compliance on a rigid one~\cite{sharp2016,johnson1985}, so a rigid substrate isolates how the geometry of the interface (lattice mismatch, relative orientation, moir\'e structure) shapes the response of the layer.
It is also a first approximation whenever the substrate is much stiffer than the layer, so that its deformations, its phonons and the back-action of the layer on it can be neglected.

In LAMMPS~\cite{lammps2022} such a substrate has no dedicated command.
Explicit fixed substrate atoms cost a neighbour list and make quasicrystalline or optical potentials awkward; \cmd{fix addforce} with atom-style variables handles a few analytic waves but is slow and cannot express a lattice sum of wells; \cmd{fix external} moves the problem outside LAMMPS; the \cmd{wall} fixes act along $z$ only.

\begin{figure}[t]
\includegraphics[width=\columnwidth]{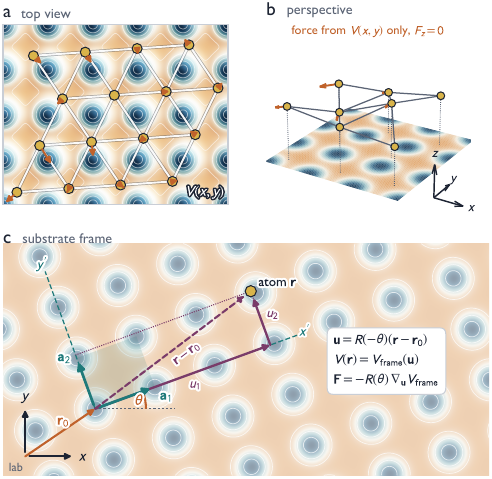}
\caption{What the fix does.
(a) Top view of a bonded layer (dots, springs) on a rigid substrate $V(x,y)$ (Gaussian wells on a square lattice); arrows: forces $\F_i=-\nabla V(\rr_i)$.
(b) Perspective: $V$ is a function of $(x,y)$ only, so each atom of a buckled layer feels the potential of the point below it, at any height, and no force along $z$.
(c) The substrate frame (lattice $\aaa_1,\aaa_2$, wave vectors), placed by an origin $\rr_0$ and a counter-clockwise angle $\theta$; $\uu=(u_1,u_2)$: the coordinates of the atom in that frame, i.e.\ the components of $\rr-\rr_0$ along the rotated axes $x'$ and $y'$.}
\label{fig:concept}
\end{figure}

Here we describe \cmd{fix substrate}, a compiled one-body fix (EXTRA-FIX package) that adds a periodic in-plane potential $V(x,y)$ to a group of atoms (Fig.~\ref{fig:concept}).
We define the potentials (Sec.~\ref{sec:model}), the implementation (Sec.~\ref{sec:impl}), its validation and cost (Secs.~\ref{sec:val} and \ref{sec:perf}), and applications on known physics (Sec.~\ref{sec:apps}).

%=====================================================================================================================
\section{Model and functional forms}\label{sec:model}
%=====================================================================================================================
\emph{Frame.}
Every style defines a potential $V_{\rm frame}(\uu)$ in a substrate frame.
The lab-frame potential is
\begin{align}
V(\rr)&=V_{\rm frame}(\uu),\label{eq:frame}\\
\uu&=R(-\theta)\,(\rr-\rr_0),\label{eq:uframe}
\end{align}
where $\rr=(x,y)$ are the in-plane coordinates, $R(\theta)$ the rotation by $\theta$, and $\rr_0$, $\theta$ the keywords \cmd{origin} and \cmd{angle} [Fig.~\ref{fig:concept}(c)].
The force, $\F=-R(\theta)\nabla_{\uu}V_{\rm frame}$, has no $z$ component.
Rotating the substrate rather than the layer keeps the box aligned with the layer.

\begin{figure*}[t]
\includegraphics[width=\textwidth]{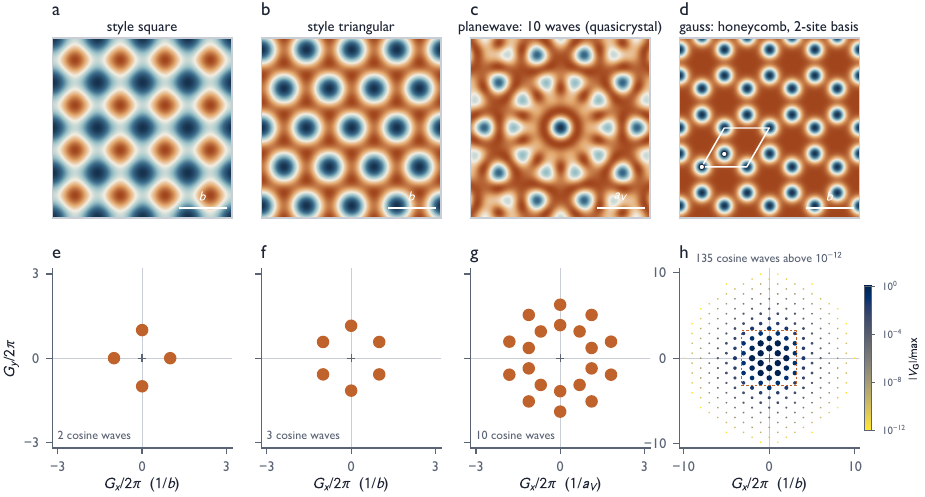}
\caption{Functional forms.
(a--d) $V$ over a $4\times4$ window (dark: minima): (a) \cmd{square}; (b) \cmd{triangular} (3 waves); (c) \cmd{planewave}, decagonal quasicrystal of Eq.~\eqref{eq:qc} (10 waves, length unit $a_V$); (d) \cmd{gauss}, honeycomb wells, $\sigma=0.12\,b$ (white rhombus: unit cell; open circles: basis).
(e--h) Fourier amplitudes $|V_\G|$ at $\G/2\pi$ (disc area $\propto|V_\G|$): (e--g) the waves entered by the user; (h) the wells of (d), 135 waves above $10^{-12}$ of the largest (colour: logarithmic; dashed square: range of e--g).}
\label{fig:forms}
\end{figure*}

\emph{Plane waves.}
Style \cmd{planewave} is a finite Fourier sum,
\begin{equation}
V_{\rm frame}(\uu)=\sum_{j=1}^{N_w}A_j\cos(\G_j\cdot\uu+\phi_j),
\label{eq:pw}
\end{equation}
with amplitudes $A_j$ (energy), wave vectors $\G_j$ (inverse length) and phases $\phi_j$.
Each term is a pair $\pm\G_j$ of Fourier components.
For a periodic substrate the $\G_j$ are vectors of its reciprocal lattice.
Any periodic potential is of this form, and so is any quasiperiodic one; the user supplies the waves.
Table~\ref{tab:waves} lists the waves of the two shorthand styles and of the quasicrystal used below (see also the Supporting Information of Ref.~\cite{vanossi2012}), and Fig.~\ref{fig:forms} shows them.
Style \cmd{square},
\begin{equation}
V_{\rm frame}=-\tfrac{V_0}{4}\left[\cos(2\pi u_x/b)+\cos(2\pi u_y/b)\right],
\end{equation}
is a shorthand for two waves with corrugation (maximum minus minimum) $V_0$ and period $b$.
Style \cmd{triangular} is the first shell of a triangular lattice of spacing $b$,
\begin{equation}
V_{\rm frame}=-\tfrac{2V_0}{9}\sum_{j=1}^{3}\cos(\G_j\cdot\uu),\label{eq:tri}
\end{equation}
with the $\G_j$ of Table~\ref{tab:waves} and minima on the lattice sites.
The decagonal quasicrystal~\cite{mikhael2008,prl2025,han2026} is the interference pattern of five laser beams with wave vectors $\mathbf k_m$, $|\mathbf k_m|=2\pi/a_V$, at angles $2\pi m/5$,
\begin{align}
V&=-\frac{V_0}{25}\Big|\sum_{m=0}^{4}e^{i\mathbf k_m\cdot\uu}\Big|^2\nonumber\\
&=-\frac{V_0}{5}-\frac{2V_0}{25}\sum_{m<n}\cos\big[(\mathbf k_m-\mathbf k_n)\cdot\uu\big].
\label{eq:qc}
\end{align}
The $\mathbf k_m$ are the beams, not waves of $V$: the waves of $V$ are their ten differences $\G=\mathbf k_m-\mathbf k_n$, entered as ten \cmd{planewave} terms.
The constant $-V_0/5$ only shifts the energy and is left out.

\begin{table}[t]
\caption{Waves of the shorthand styles and of the decagonal potential, Eq.~\eqref{eq:pw} with all $\phi_j=0$; each potential has corrugation $V_0$.}
\label{tab:waves}
\begin{ruledtabular}
\begin{tabular}{@{}lccl@{}}
style & $N_w$ & $A_j$ & $\G_j$\\
\hline
\cmd{square} & 2 & $-V_0/4$ & $\frac{2\pi}{b}(1,0)$, $\frac{2\pi}{b}(0,1)$\\
\cmd{triangular} & 3 & $-2V_0/9$ & $G(0,1)$, $G(\mp\frac{\sqrt3}{2},-\frac12)$; $G=\frac{4\pi}{\sqrt3\,b}$\\
decagonal & 10 & $-2V_0/25$ & $\mathbf k_m-\mathbf k_n$, $m<n$\\
\end{tabular}
\end{ruledtabular}
\end{table}

\emph{Gaussian wells on a lattice.}
Style \cmd{gauss} places one Gaussian well on every site of a Bravais lattice $\{n_1\aaa_1+n_2\aaa_2\}$ with a basis $\{\mathbf b_k\}_{k=1}^{N_B}$:
\begin{align}
V_{\rm frame}(\uu)&=-V_0\sum_{n_1,n_2}\sum_{k=1}^{N_B}w\big(|\uu-n_1\aaa_1-n_2\aaa_2-\mathbf b_k|\big),\label{eq:gauss}\\
w(d)&=\exp\!\left(-\frac{d^2}{2\sigma^2}\right)S\!\left(\frac{d-r_{\rm in}}{r_c-r_{\rm in}}\right),\label{eq:well}
\end{align}
for $d<r_c$, and $w=0$ for $d\ge r_c$.
This is the natural model of an optical lattice of tweezers, of adsorption sites or of lithographic patterns~\cite{cao2019,cao2021,cao2022}, like the one used for nanohighways~\cite{panizon2023}.
Narrow wells would need many plane waves [135 for Fig.~\ref{fig:forms}(d,h)], hence a real-space style.

By default $r_c=8.6\sigma$, where $e^{-r_c^2/2\sigma^2}<10^{-16}$, and $r_{\rm in}=r_c$: the wells are exact to double precision and their tails overlap.
A shorter cut-off is smoothed by the $C^\infty$ step
\begin{equation}
S(p)=\left[1+\exp\left(\frac{1}{1-p}-\frac1p\right)\right]^{-1},\label{eq:step}
\end{equation}
with $S=1$ for $p\le0$ and $S=0$ for $p\ge1$, all of whose derivatives vanish at both ends [Fig.~\ref{fig:taper} in Appendix~\ref{app:val}].
Polynomial tapers are not offered: a $C^2$ step has a jump in the third derivative, and in our tests it gave spurious results at the Aubry transition, which depends on the higher derivatives of $V$ at its maxima.
A hard cut-off is allowed with a warning.

\emph{Commensurability with the box.}
A periodic box can only hold a substrate that repeats with it.
At \cmd{init} the fix checks that every periodic box vector $\mathbf L$ satisfies $\G_j\cdot R(-\theta)\mathbf L\in2\pi\mathbb Z$ for every wave, or is a lattice vector of the wells, and warns otherwise ($V$ would jump when an atom is re-wrapped).
An incommensurate layer is therefore simulated in a periodic approximant cell, nearly commensurate with both lattices~\cite{approxcell}.

%=====================================================================================================================
\section{Implementation}\label{sec:impl}
\begin{figure*}[t]
\includegraphics[width=\textwidth]{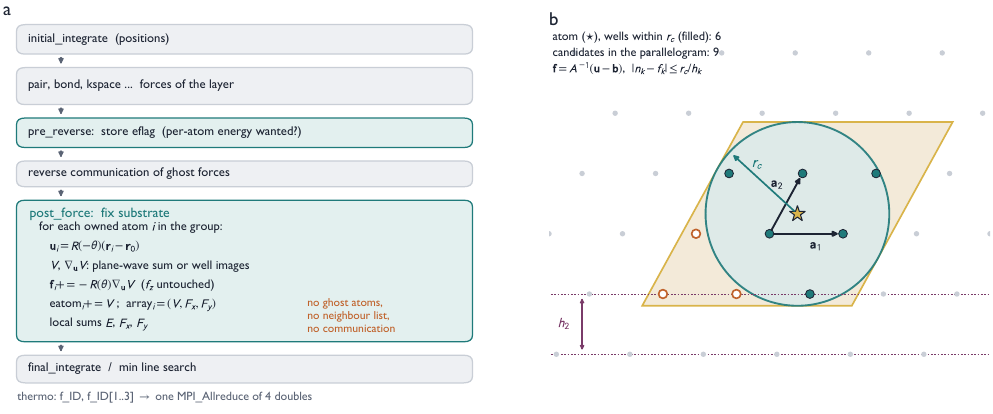}
\caption{Implementation.
(a) Where the fix acts in a LAMMPS step.
(b) Image search for Gaussian wells on an oblique lattice: atom ($\star$), candidate cells $|n_i-f_i|\le r_c/h_i$ (shaded, open circles), wells within $r_c$ (filled); $h_2$: spacing of the lattice lines parallel to $\aaa_1$.}
\label{fig:impl}
\end{figure*}

%=====================================================================================================================
The fix is a single loop over the atoms owned by each MPI rank [Fig.~\ref{fig:impl}(a)]: it maps $\rr_i$ to $\uu_i$, evaluates $V$ and $\nabla_\uu V$, and adds the rotated force.
It acts in \cmd{post\_force} (and \cmd{min\_post\_force}, \cmd{post\_force\_respa}), after the reverse communication, so it never touches ghost atoms and needs neither a neighbour list nor communication.

\emph{Plane waves} cost one $\cos$ and one $\sin$ per wave and atom, $O(N N_w)$.

\emph{Gaussian wells} need all the wells within $r_c$ of $\uu$, for any lattice, basis and $\sigma$.
Figure~\ref{fig:impl}(b) shows how the fix finds them.
For basis site $\mathbf b_k$ it writes $\uu-\mathbf b_k=f_1\aaa_1+f_2\aaa_2$, i.e.\ it computes the lattice (fractional) coordinates $(f_1,f_2)$ of the atom by inverting the $2\times2$ matrix whose columns are $\aaa_1$ and $\aaa_2$.
The circle of radius $r_c$ around the atom fits in the parallelogram $|n_i-f_i|\le r_c/h_i$ ($i=1,2$), where $h_1$ and $h_2$ are the spacings of the lattice lines parallel to $\aaa_2$ and $\aaa_1$.
The fix loops over the few integer pairs $(n_1,n_2)$ in this parallelogram and evaluates the exponential only for the wells inside the circle, since $w=0$ beyond $r_c$ [Eq.~\eqref{eq:well}].
Atoms may sit anywhere, wrapped or not, the cost per atom is fixed by $\sigma$ and the lattice, and no cell list is needed.

With \cmd{fix\_modify ID energy yes} the substrate energy enters the potential energy and \cmd{compute pe/atom}, which energy minimization requires.
The fix exposes a global scalar, the energy $E=\sum_iV(\rr_i)$; a global vector, the total substrate force on the group (the pinning or friction force on a sliding layer); and a per-atom array \cmd{f\_ID[1..3]} $=(V_i,F_{x,i},F_{y,i})$ for \cmd{dump custom}.
Global sums are reduced over ranks only when an output asks for them.
Dynamic groups, r-RESPA and 2D or 3D runs are supported.
The fix adds no virial (a one-body periodic field has no well-defined one under periodic boundaries; the box is in any case fixed by commensurability) and writes nothing to restart files.
As for any force-adding fix, it goes before \cmd{setforce}, and \cmd{enforce2d} last.

The syntax is
{\footnotesize
\begin{verbatim}
fix ID group substrate style args keyword value ...
  square    V0 b
  triangular V0 b
  planewave Nw A1 kx1 ky1 phi1 ... ANw kxNw kyNw phiNw
  gauss     V0 sigma a1x a1y a2x a2y NB bx1 by1 ...
  keywords: origin x0 y0 | angle theta(deg)
            cutoff rc | taper rin       (gauss)
\end{verbatim}}
with energies, lengths and wave vectors in the units of the run; \texttt{kx}, \texttt{ky} are the components of $\G_j$ and \texttt{bx}, \texttt{by} those of $\mathbf b_k$.
The following example relaxes a triangular layer of 120 atoms with harmonic springs on a triangular lattice of wells of the same spacing:
{\footnotesize
\begin{verbatim}
fix  sub all substrate gauss 1.0 0.25 &
     1.0 0.0 0.5 0.8660254037844386 1 0.0 0.0
fix_modify sub energy yes   # needed by minimize
fix  2d all enforce2d       # last
min_style cg
minimize 0.0 1.0e-10 10000 100000
\end{verbatim}}

%=====================================================================================================================
\section{Validation}\label{sec:val}
%=====================================================================================================================
We tested the fix against an independent Python implementation of Eqs.~\eqref{eq:frame}--\eqref{eq:step}, against exact results, and for internal consistency; Table~\ref{tab:val} and Fig.~\ref{fig:val} in Appendix~\ref{app:val} summarise the tests.
Errors are scale-relative; two independent double-precision references differ by up to $2\times10^{-14}$, the floor of the comparison.

\begin{figure*}[t]
\includegraphics[width=\textwidth]{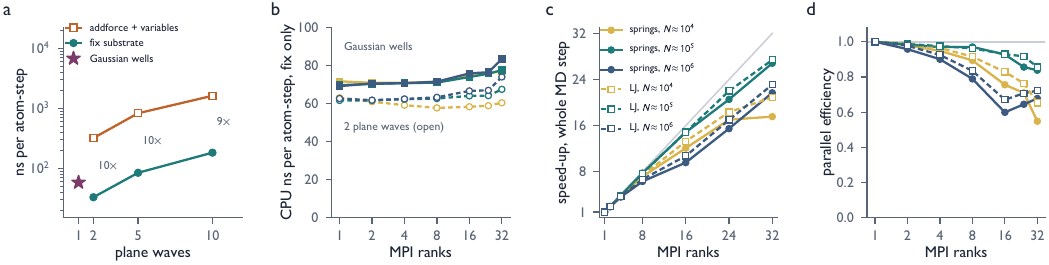}
\caption{Cost and parallel scaling.
(a) One rank ($N=102\,960$): substrate cost per atom and step vs number of plane waves, \cmd{fix substrate} and \cmd{fix addforce} with atom-style variables (numbers: ratios); $\star$: Gaussian wells, $\sigma=0.1\,b$.
(b--d) One 32-core node, one rank per core, $N\approx10^4$, $10^5$, $10^6$ (colours): (b) CPU time of the fix per atom and step, bonded layer on Gaussian wells (filled) and on two plane waves (open); (c) speed-up of the whole MD step on Gaussian wells, spring (filled) and Lennard-Jones (open) layers; line: ideal; (d) parallel efficiency.}
\label{fig:perf}
\end{figure*}

Energies and forces on 13 substrates (plane waves, Gaussian wells on four lattices and with a basis, tapered wells, rotated and shifted frames) and 26 minimized states agree with the reference to $\le4\times10^{-14}$, and are invariant under a joint rotation and shift of atoms and substrate to the same level.
The NVE energy error scales as $\delta t^2$, an overdamped driven particle has the exact mean velocity to $2.5\times10^{-7}$, and per-atom results are bitwise identical on 1, 2 and 4 ranks.
Without \cmd{fix\_modify energy yes}, \cmd{cg} stops after one iteration with a wrong energy.

%=====================================================================================================================
\section{Performance}\label{sec:perf}
%=====================================================================================================================
The cost of the fix is the \cmd{Modify} time of a run with the fix minus that of the same run without it.
Figure~\ref{fig:perf}(a) compares it on one rank with the same waves written as atom-style variables for \cmd{fix addforce}: a plane wave costs about 17\,ns per atom and step, ten times less.
Gaussian wells ($\sigma=0.1\,b$) cost as much as four plane waves, against more than 200 waves for their plane-wave equivalent.
Parallel scaling was measured on one 32-core node of the Leonardo Booster partition (CINECA), one rank per core, for a bonded or a Lennard-Jones layer.
Figure~\ref{fig:perf}(b) shows that the cost per atom of the fix is constant up to 8 ranks and rises by at most 20\% at 32, where cores share the memory bandwidth.
Figures~\ref{fig:perf}(c,d) show the speed-up of the whole MD step, with 85\% parallel efficiency on 32 ranks at $N\approx10^5$.

%=====================================================================================================================
\section{Applications}\label{sec:apps}
%=====================================================================================================================
We test the fix on problems with known answers, first in periodic cells (Sec.~\ref{sec:apps_pbc}) and then with open boundaries (Sec.~\ref{sec:apps_obc}).
Inputs and analysis scripts are in the public repository (Sec.~\ref{sec:avail}).

\subsection{Periodic cells}\label{sec:apps_pbc}

\begin{figure}[t]
\includegraphics[width=\columnwidth]{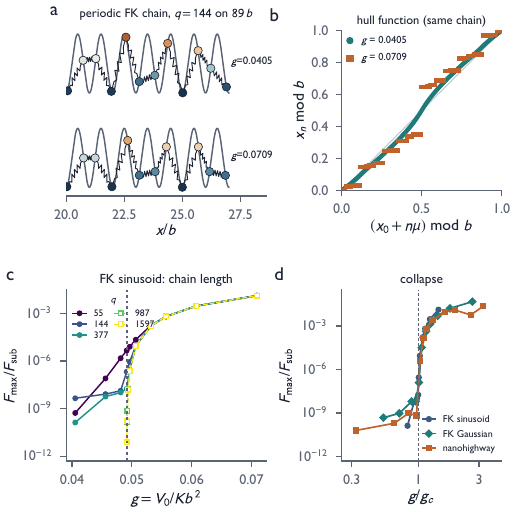}
\caption{Aubry transition.
(a) Sketch from the relaxed states of a periodic FK chain ($q=144$ atoms on 89 periods, springs $K$) on the sinusoid, atoms coloured by \cmd{f\_ID[1]}$/V_0$, at $g=0.0405$ and 0.0709 ($g_c=0.0492$).
(b) Hull function of the same chain.
(c) Static friction $F_{\max}$ over the largest single-atom substrate force $F_{\rm sub}$ vs $g$ for chains of $q$ atoms: drags (filled), Peierls--Nabarro barriers (open); dashed: $g_c$.
(d) $F_{\max}/F_{\rm sub}$ vs $g/g_c$: FK sinusoid and FK Gaussian wells ($q=377$), nanohighway (S209).
Values below $10^{-12}$ clipped.}
\label{fig:aubry}
\end{figure}

\emph{Frenkel--Kontorova chains and nanohighways.}
For a chain of springs $K$ on a substrate of period $b$ we use the coupling $g=V_0/Kb^2$, with $V_0$ the corrugation of the sinusoid or the depth of the Gaussian wells.
The standard-map parameter is then $K_{\rm SM}=V''_{\min}/K=2\pi^2g$ for the sinusoid and $g\,b^2/\sigma^2$ for wells of width $\sigma$, so the known transitions at the golden-mean density, $K_{\rm SM}=0.9716$~\cite{aubry1983,greene1979} and 0.5639 ($\sigma=0.1\,b$), are at $g_c=0.04922$ and $0.005639$.
Figures~\ref{fig:aubry}(a,b) show Aubry's analyticity breaking directly in relaxed chains: the hull function is continuous below $g_c$ and a staircase above it.
Figure~\ref{fig:aubry}(c) shows the static friction from quasi-static drags at fixed centre of mass: a size-dependent remnant below $g_c$, size independent above it.
For the two longest chains it is estimated from the Peierls--Nabarro barrier computed by the reference code.
A triangular layer of spacing $2b/\sqrt3$ on square Gaussian wells is commensurate across and incommensurate along one direction, a nanohighway~\cite{panizon2023}, which maps onto an FK chain (real-space views in Fig.~\ref{fig:highway}).
Figure~\ref{fig:aubry}(d) shows that the three systems collapse onto one curve against $g/g_c$.

\begin{figure}[t]
\includegraphics[width=\columnwidth]{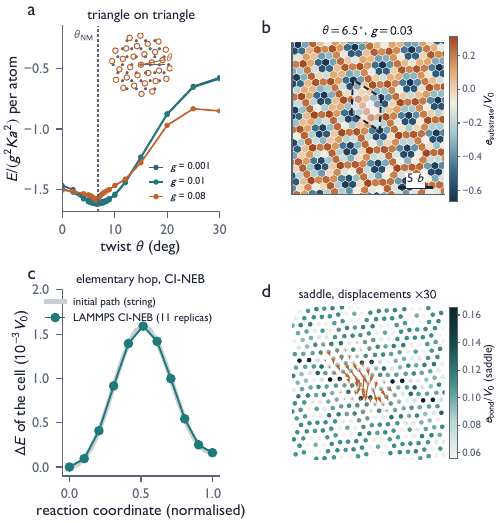}
\caption{Triangular spring layer ($a=1.189523\,b$) on a triangular three-wave substrate, periodic approximant cells.
(a) Relaxed energy vs twist, $g=V_0/Ka^2=0.001$, 0.01, 0.08; dashed: Novaco--McTague angle; inset: substrate sites (dots) and twisted layer (circles).
(b) Per-atom substrate energy (Voronoi cells), $\theta=6.50^\circ$, $g=0.03$; shaded: moir\'e cell.
(c) CI-NEB energy along the hop ($\theta=6.50^\circ$, $g=0.06$, $N=5293$); grey: initial string path.
(d) Displacements to the saddle ($\times30$) over the per-atom bond energy at the saddle.}
\label{fig:tritri}
\end{figure}

\emph{Twisted triangular layers.}
A triangular layer on a triangular substrate rotates by the Novaco--McTague angle~\cite{nm1977}, as seen for colloids on optical lattices~\cite{brazda2018,mandelli2015prl}.
The same theory describes the orientation of van der Waals heterostructures when the layers stay flat and the substrate is stiff~\cite{silva2020,liao2023}; out-of-plane corrugation and substrate deformation can instead favour alignment~\cite{guerra2017}.
Figure~\ref{fig:tritri}(a) shows the relaxed energy vs twist at the mismatch of Ref.~\cite{brazda2018} ($a/b=1.189523$), in approximant cells with strain $\le10^{-5}$~\cite{approxcell}.
At weak coupling it follows linear response~\cite{nm1977,prl2025}, with its minimum at $6.75^\circ$ against $6.79^\circ$; as $g$ grows the minimum moves to $6.5^\circ$ and sharpens.
The per-atom energy in Fig.~\ref{fig:tritri}(b) shows the moir\'e pattern.

\emph{Elementary hop of a pinned layer.}
With \cmd{fix\_modify energy yes} the fix works unchanged with the NEB method of the REPLICA package~\cite{henkelman2000}, which gives access to the activated dynamics of the pinned state.
Figure~\ref{fig:tritri}(c) shows the CI-NEB path of a hop in a pinned twisted layer, a rearrangement at a kink of its moir\'e wall network.
Figure~\ref{fig:tritri}(d) shows that a few tens of atoms move, where the bonds are most strained.

\begin{figure}[t]
\includegraphics[width=\columnwidth]{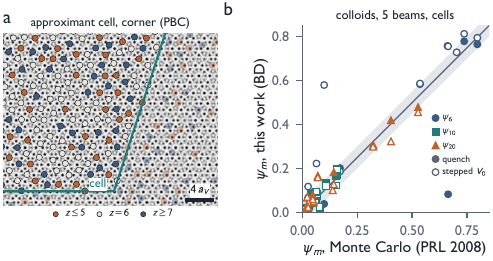}
\caption{Colloids on the five-beam light field in periodic approximant cells~\cite{approxcell}.
(a) Corner of a cell of 664 colloids ($V_0=15\,k_BT$, low-density set of Ref.~\cite{schmiedeberg2008}) over the field (dark: wells); periodic images faded; colour: Delaunay coordination $z$.
(b) $\psi_6$, $\psi_{10}$, $\psi_{20}$ from Brownian dynamics vs the Monte Carlo values of Ref.~\cite{schmiedeberg2008} at their 13 tabulated points, cells of 584--985 colloids; filled: $V_0$ set at once; open: raised in steps; band: $\pm0.05$.}
\label{fig:qcpbc}
\end{figure}

\emph{Colloids on a quasicrystalline light field.}
In periodic cells a quasiperiodic substrate must be approximated too; the search for such cells, and the twist energy of a spring layer in them, are the subject of a separate paper~\cite{approxcell}, and here we use them to test the dynamics.
Five interfering laser beams give the waves of Eq.~\eqref{eq:qc}.
Figure~\ref{fig:qcpbc}(a) shows colloids with a Yukawa pair interaction in an approximant cell, evolved by Brownian dynamics with \cmd{fix brownian}.
Figure~\ref{fig:qcpbc}(b) compares their bond-order parameters with the Monte Carlo phase diagram of Ref.~\cite{schmiedeberg2008}: the simulations reproduce most of it.

\subsection{Finite systems and open boundaries}\label{sec:apps_obc}

\begin{figure}[t]
\includegraphics[width=\columnwidth]{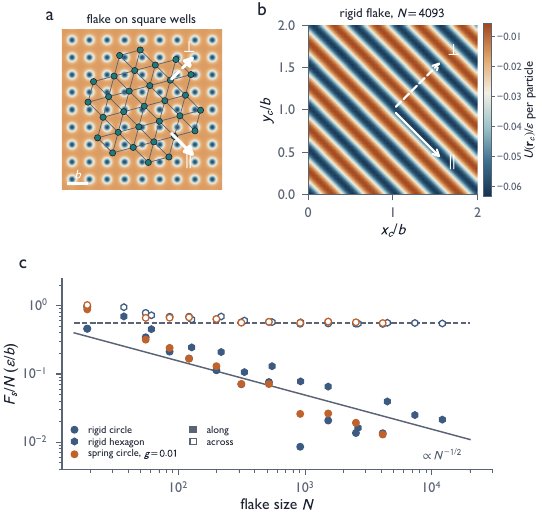}
\caption{Flakes on a nanohighway (triangular, spacing $\sqrt{3/2}\,b$, at $15^\circ$ on square Gaussian wells~\cite{panizon2023}), open boundaries.
(a) Sketch: wells (dark), circular flake with its bonds, drag directions along ($\parallel$) and across ($\perp$) the corridors.
(b) Energy per particle of a rigid circular flake ($N=4093$) vs its centre of mass.
(c) Static friction per particle vs $N$ along (filled) and across (open): rigid circles and hexagons (blue), spring circles ($g=V_0/Kb^2=0.01$, orange); lines: fits $\propto N^{-1/2}$ and constant.}
\label{fig:flakes}
\end{figure}

\emph{Flakes.}
A finite cluster needs no commensurate box.
For the type-B contact of Panizon \emph{et al.}~\cite{panizon2023}, a triangular flake commensurate along one direction only, the static friction per particle was found to be constant across the low-energy corridors and to decay as $N^{-1/2}$ along them.
We built circular and hexagonal flakes of 19--12\,097 particles with FLAKE~\cite{flake2026} and scanned their centre of mass with \cmd{displace\_atoms} and \cmd{run 0}.
Figure~\ref{fig:flakes}(b) shows the straight corridors of the energy landscape, and Fig.~\ref{fig:flakes}(c) the static friction per particle: it tends to a constant across the corridors and follows $N^{-1/2}$ along them, with shape-dependent edge scatter.
Flakes with harmonic springs ($g=0.01$), dragged quasi-statically by a tether on the centre of mass and relaxed at every step, behave the same way: the rigid-flake picture of Ref.~\cite{panizon2023} survives mild elasticity in this size range, while in larger contacts elasticity eventually limits superlubricity~\cite{sharp2016}.
The same protocol applies to real materials: \cref{app:mos2} drags Stillinger-Weber MoS$_2$ flakes on a rigid graphene landscape and recovers the edge pinning measured and simulated by Liao \emph{et al.}~\cite{liao2022}.

\begin{figure}[t]
\includegraphics[width=\columnwidth]{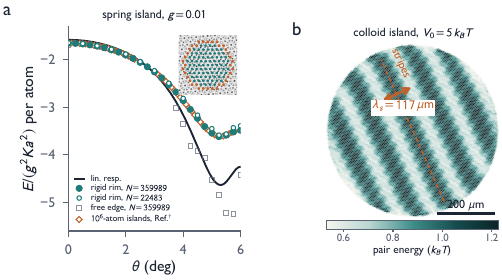}
\caption{Finite systems on the decagonal potential, open boundaries.
(a) Relaxation energy per mobile atom vs twist, circular spring islands ($a_V/a=0.931$, $g=0.01$) with their outermost ring fixed (circles; $N=22\,483$ and $359\,989$) and with a free edge (squares, $N=359\,989$); diamonds: $10^6$-atom islands of Ref.~\cite{prl2025} ($\dagger$: read off its Fig.~3); line: linear response; inset: island (teal) and fixed ring (copper) on $V$ (dark: minima).
(b) Per-atom pair energy in an island of 10\,699 WCA colloids at $V_0=5\,k_BT$ (system of Ref.~\cite{han2026}); arrow: one stripe period $\lambda_s$.}
\label{fig:qcobc}
\end{figure}

\emph{Islands on a quasicrystal.}
A finite island avoids quasicrystal approximant cells altogether.
Following Ref.~\cite{prl2025}, we relaxed circular spring islands of $2.2\times10^4$ to $3.6\times10^5$ atoms with their outermost ring held at the ideal lattice positions (\cmd{fix setforce}), which fixes the mean lattice and twist, and rotated the substrate with \cmd{angle}.
Figure~\ref{fig:qcobc}(a) shows the energy lowering per mobile atom: it is size independent within 1\%, follows the million-atom islands of Ref.~\cite{prl2025} within a few percent, and has its minimum at $5.25^\circ$ (grid $0.25^\circ$) against $5.31^\circ$ from linear response.
With a free edge the island lowers its energy further by a uniform rotation and strain of its mean lattice, so its energy at a nominal twist is a different quantity.
Figure~\ref{fig:qcobc}(b) shows an island of colloids with the nonlinear WCA interaction in the same decagonal field, the system of Han \emph{et al.}~\cite{han2026}: the per-atom pair energy shows their moir\'e stripes, with the published period and orientation.

%=====================================================================================================================
\section{Limitations and outlook}\label{sec:limits}
%=====================================================================================================================
The substrate is rigid and static: it has no phonons, its parameters cannot vary during a run, and it depends on $x$ and $y$ only; a moving substrate is equivalent to driving the layer, which LAMMPS already does.
There are no OPENMP, KOKKOS or GPU variants.
Natural extensions are a $z$-dependent envelope, time-dependent amplitudes for optical potentials, and a tabulated style for measured landscapes.

%=====================================================================================================================
\section*{Code availability}\label{sec:avail}
%=====================================================================================================================
The fix (\cmd{fix\_substrate.h}, \cmd{fix\_substrate.cpp}), its documentation page and three examples are submitted to LAMMPS as part of the EXTRA-FIX package (pull request \url{https://github.com/lammps/lammps/pull/5381}; tested with the 2 September 2026 patch release and the development version of 13 December 2026), under the GPL-2.0 license of LAMMPS.
The substrate potentials follow those of the Python package FLAKE~\cite{flake2026}, which grew out of the models of Ref.~\cite{panizon2023}.
The C++ code, the unit tests, the documentation page and the example inputs were written with the assistance of the AI coding assistant Claude Code (Anthropic; Claude Opus models), following the author's Python implementation in FLAKE.
The author designed the fix and its interface, and reviewed, tested and validated all of it, including against the independent Python reference implementation described in Sec.~\ref{sec:val}.
The independent Python reference implementation, the validation and benchmark scripts of Secs.~\ref{sec:val}--\ref{sec:apps}, and the inputs of the applications (except the approximant-cell runs of Fig.~\ref{fig:qcpbc}) are archived on Zenodo~\cite{zenodo_fixsubstrate}.

\begin{acknowledgments}
We thank E.~Tosatti, A.~Vanossi, J.~Wang and D.~Han for useful discussions.
We acknowledge ISCRA for awarding this project access to the LEONARDO supercomputer, owned by the EuroHPC Joint Undertaking, hosted by CINECA (Italy), through the ISCRA-C project ZENZERO.
\end{acknowledgments}

\section*{Declaration of competing interest}
The author declares no competing interests.

\section*{Declaration of generative AI and AI-assisted technologies in the manuscript preparation process}
During the preparation of this work the author used Claude (Anthropic) in order to revise and correct the language of the author's draft of the manuscript.
After using this tool, the author reviewed and edited the content as needed and takes full responsibility for the content of the publication.

\bibliographystyle{apsrev4-2-doilink}
\bibliography{refs}

\begin{thebibliography}{42}%
\makeatletter
\providecommand \@ifxundefined [1]{%
 \@ifx{#1\undefined}
}%
\providecommand \@ifnum [1]{%
 \ifnum #1\expandafter \@firstoftwo
 \else \expandafter \@secondoftwo
 \fi
}%
\providecommand \@ifx [1]{%
 \ifx #1\expandafter \@firstoftwo
 \else \expandafter \@secondoftwo
 \fi
}%
\providecommand \natexlab [1]{#1}%
\providecommand \enquote  [1]{``#1''}%
\providecommand \bibnamefont  [1]{#1}%
\providecommand \bibfnamefont [1]{#1}%
\providecommand \citenamefont [1]{#1}%
\providecommand \href@noop [0]{\@secondoftwo}%
\providecommand \href [0]{\begingroup \@sanitize@url \@href}%
\providecommand \@href[1]{\@@startlink{#1}\@@href}%
\providecommand \@@href[1]{\endgroup#1\@@endlink}%
\providecommand \@sanitize@url [0]{\catcode `\\12\catcode `\$12\catcode
  `\&12\catcode `\#12\catcode `\^12\catcode `\_12\catcode `\%12\relax}%
\providecommand \@@startlink[1]{}%
\providecommand \@@endlink[0]{}%
\providecommand \url  [0]{\begingroup\@sanitize@url \@url }%
\providecommand \@url [1]{\endgroup\@href {#1}{\urlprefix }}%
\providecommand \urlprefix  [0]{URL }%
\providecommand \Eprint [0]{\href }%
\providecommand \doibase [0]{https://doi.org/}%
\providecommand \selectlanguage [0]{\@gobble}%
\providecommand \bibinfo  [0]{\@secondoftwo}%
\providecommand \bibfield  [0]{\@secondoftwo}%
\providecommand \translation [1]{[#1]}%
\providecommand \BibitemOpen [0]{}%
\providecommand \bibitemStop [0]{}%
\providecommand \bibitemNoStop [0]{.\EOS\space}%
\providecommand \EOS [0]{\spacefactor3000\relax}%
\providecommand \BibitemShut  [1]{\csname bibitem#1\endcsname}%
\let\auto@bib@innerbib\@empty
%</preamble>
\bibitem [{\citenamefont {Braun}\ and\ \citenamefont
  {Kivshar}(2004)}]{braun2004}%
  \BibitemOpen
  \bibfield  {author} {\bibinfo {author} {\bibfnamefont {O.~M.}\ \bibnamefont
  {Braun}}\ and\ \bibinfo {author} {\bibfnamefont {Y.~S.}\ \bibnamefont
  {Kivshar}},\ }\href {https://doi.org/10.1007/978-3-662-10331-9}
  {\textcolor{black}{\emph {\bibinfo {title} {The {Frenkel--Kontorova} Model:
  Concepts, Methods, and Applications}}}}\ (\bibinfo  {publisher} {Springer},\
  \bibinfo {address} {Berlin},\ \bibinfo {year} {2004})\BibitemShut {NoStop}%
\bibitem [{\citenamefont {Prandtl}(1928)}]{prandtl1928}%
  \BibitemOpen
  \bibfield  {author} {\bibinfo {author} {\bibfnamefont {L.}~\bibnamefont
  {Prandtl}},\ }\bibfield  {title} {\bibinfo {title} {Ein {G}edankenmodell zur
  kinetischen {T}heorie der festen {K}{\"o}rper},\ }\href
  {https://doi.org/10.1002/zamm.19280080202} {\textcolor{black}{\bibfield
  {journal} {\bibinfo  {journal} {Z. Angew. Math. Mech.}\ }\textbf {\bibinfo
  {volume} {8}},\ \bibinfo {pages} {85} (\bibinfo {year} {1928})}}\BibitemShut
  {NoStop}%
\bibitem [{\citenamefont {Tomlinson}(1929)}]{tomlinson1929}%
  \BibitemOpen
  \bibfield  {author} {\bibinfo {author} {\bibfnamefont {G.~A.}\ \bibnamefont
  {Tomlinson}},\ }\bibfield  {title} {\bibinfo {title} {A molecular theory of
  friction},\ }\href {https://doi.org/10.1080/14786440608564819}
  {\textcolor{black}{\bibfield  {journal} {\bibinfo  {journal} {Philos. Mag.}\
  }\textbf {\bibinfo {volume} {7}},\ \bibinfo {pages} {905} (\bibinfo {year}
  {1929})}}\BibitemShut {NoStop}%
\bibitem [{\citenamefont {Vanossi}\ \emph {et~al.}(2013)\citenamefont
  {Vanossi}, \citenamefont {Manini}, \citenamefont {Urbakh}, \citenamefont
  {Zapperi},\ and\ \citenamefont {Tosatti}}]{vanossi2013}%
  \BibitemOpen
  \bibfield  {author} {\bibinfo {author} {\bibfnamefont {A.}~\bibnamefont
  {Vanossi}}, \bibinfo {author} {\bibfnamefont {N.}~\bibnamefont {Manini}},
  \bibinfo {author} {\bibfnamefont {M.}~\bibnamefont {Urbakh}}, \bibinfo
  {author} {\bibfnamefont {S.}~\bibnamefont {Zapperi}},\ and\ \bibinfo {author}
  {\bibfnamefont {E.}~\bibnamefont {Tosatti}},\ }\bibfield  {title} {\bibinfo
  {title} {Colloquium: Modeling friction: From nanoscale to mesoscale},\ }\href
  {https://doi.org/10.1103/RevModPhys.85.529} {\textcolor{black}{\bibfield
  {journal} {\bibinfo  {journal} {Rev. Mod. Phys.}\ }\textbf {\bibinfo {volume}
  {85}},\ \bibinfo {pages} {529} (\bibinfo {year} {2013})}}\BibitemShut
  {NoStop}%
\bibitem [{\citenamefont {Novaco}\ and\ \citenamefont
  {McTague}(1977)}]{nm1977}%
  \BibitemOpen
  \bibfield  {author} {\bibinfo {author} {\bibfnamefont {A.~D.}\ \bibnamefont
  {Novaco}}\ and\ \bibinfo {author} {\bibfnamefont {J.~P.}\ \bibnamefont
  {McTague}},\ }\bibfield  {title} {\bibinfo {title} {Orientational
  epitaxy---the orientational ordering of incommensurate structures},\ }\href
  {https://doi.org/10.1103/PhysRevLett.38.1286} {\textcolor{black}{\bibfield
  {journal} {\bibinfo  {journal} {Phys. Rev. Lett.}\ }\textbf {\bibinfo
  {volume} {38}},\ \bibinfo {pages} {1286} (\bibinfo {year}
  {1977})}}\BibitemShut {NoStop}%
\bibitem [{\citenamefont {Aubry}\ and\ \citenamefont
  {Le~Daeron}(1983)}]{aubry1983}%
  \BibitemOpen
  \bibfield  {author} {\bibinfo {author} {\bibfnamefont {S.}~\bibnamefont
  {Aubry}}\ and\ \bibinfo {author} {\bibfnamefont {P.~Y.}\ \bibnamefont
  {Le~Daeron}},\ }\bibfield  {title} {\bibinfo {title} {The discrete
  {Frenkel--Kontorova} model and its extensions: {I}. {E}xact results for the
  ground-states},\ }\href {https://doi.org/10.1016/0167-2789(83)90233-6}
  {\textcolor{black}{\bibfield  {journal} {\bibinfo  {journal} {Physica D}\
  }\textbf {\bibinfo {volume} {8}},\ \bibinfo {pages} {381} (\bibinfo {year}
  {1983})}}\BibitemShut {NoStop}%
\bibitem [{\citenamefont {Peyrard}\ and\ \citenamefont
  {Aubry}(1983)}]{peyrard1983}%
  \BibitemOpen
  \bibfield  {author} {\bibinfo {author} {\bibfnamefont {M.}~\bibnamefont
  {Peyrard}}\ and\ \bibinfo {author} {\bibfnamefont {S.}~\bibnamefont
  {Aubry}},\ }\bibfield  {title} {\bibinfo {title} {Critical behaviour at the
  transition by breaking of analyticity in the discrete {Frenkel--Kontorova}
  model},\ }\href {https://doi.org/10.1088/0022-3719/16/9/005}
  {\textcolor{black}{\bibfield  {journal} {\bibinfo  {journal} {J. Phys. C}\
  }\textbf {\bibinfo {volume} {16}},\ \bibinfo {pages} {1593} (\bibinfo {year}
  {1983})}}\BibitemShut {NoStop}%
\bibitem [{\citenamefont {Shinjo}\ and\ \citenamefont
  {Hirano}(1993)}]{shinjo1993}%
  \BibitemOpen
  \bibfield  {author} {\bibinfo {author} {\bibfnamefont {K.}~\bibnamefont
  {Shinjo}}\ and\ \bibinfo {author} {\bibfnamefont {M.}~\bibnamefont
  {Hirano}},\ }\bibfield  {title} {\bibinfo {title} {Dynamics of friction:
  superlubric state},\ }\href {https://doi.org/10.1016/0039-6028(93)91022-H}
  {\textcolor{black}{\bibfield  {journal} {\bibinfo  {journal} {Surf. Sci.}\
  }\textbf {\bibinfo {volume} {283}},\ \bibinfo {pages} {473} (\bibinfo {year}
  {1993})}}\BibitemShut {NoStop}%
\bibitem [{\citenamefont {Hod}\ \emph {et~al.}(2018)\citenamefont {Hod},
  \citenamefont {Meyer}, \citenamefont {Zheng},\ and\ \citenamefont
  {Urbakh}}]{hod2018}%
  \BibitemOpen
  \bibfield  {author} {\bibinfo {author} {\bibfnamefont {O.}~\bibnamefont
  {Hod}}, \bibinfo {author} {\bibfnamefont {E.}~\bibnamefont {Meyer}}, \bibinfo
  {author} {\bibfnamefont {Q.}~\bibnamefont {Zheng}},\ and\ \bibinfo {author}
  {\bibfnamefont {M.}~\bibnamefont {Urbakh}},\ }\bibfield  {title} {\bibinfo
  {title} {Structural superlubricity and ultralow friction across the length
  scales},\ }\href {https://doi.org/10.1038/s41586-018-0704-z}
  {\textcolor{black}{\bibfield  {journal} {\bibinfo  {journal} {Nature}\
  }\textbf {\bibinfo {volume} {563}},\ \bibinfo {pages} {485} (\bibinfo {year}
  {2018})}}\BibitemShut {NoStop}%
\bibitem [{\citenamefont {Bohlein}\ \emph {et~al.}(2012)\citenamefont
  {Bohlein}, \citenamefont {Mikhael},\ and\ \citenamefont
  {Bechinger}}]{bohlein2012}%
  \BibitemOpen
  \bibfield  {author} {\bibinfo {author} {\bibfnamefont {T.}~\bibnamefont
  {Bohlein}}, \bibinfo {author} {\bibfnamefont {J.}~\bibnamefont {Mikhael}},\
  and\ \bibinfo {author} {\bibfnamefont {C.}~\bibnamefont {Bechinger}},\
  }\bibfield  {title} {\bibinfo {title} {Observation of kinks and antikinks in
  colloidal monolayers driven across ordered surfaces},\ }\href
  {https://doi.org/10.1038/nmat3204} {\textcolor{black}{\bibfield  {journal}
  {\bibinfo  {journal} {Nat. Mater.}\ }\textbf {\bibinfo {volume} {11}},\
  \bibinfo {pages} {126} (\bibinfo {year} {2012})}}\BibitemShut {NoStop}%
\bibitem [{\citenamefont {Brazda}\ \emph {et~al.}(2018)\citenamefont {Brazda},
  \citenamefont {Silva}, \citenamefont {Manini}, \citenamefont {Vanossi},
  \citenamefont {Guerra}, \citenamefont {Tosatti},\ and\ \citenamefont
  {Bechinger}}]{brazda2018}%
  \BibitemOpen
  \bibfield  {author} {\bibinfo {author} {\bibfnamefont {T.}~\bibnamefont
  {Brazda}}, \bibinfo {author} {\bibfnamefont {A.}~\bibnamefont {Silva}},
  \bibinfo {author} {\bibfnamefont {N.}~\bibnamefont {Manini}}, \bibinfo
  {author} {\bibfnamefont {A.}~\bibnamefont {Vanossi}}, \bibinfo {author}
  {\bibfnamefont {R.}~\bibnamefont {Guerra}}, \bibinfo {author} {\bibfnamefont
  {E.}~\bibnamefont {Tosatti}},\ and\ \bibinfo {author} {\bibfnamefont
  {C.}~\bibnamefont {Bechinger}},\ }\bibfield  {title} {\bibinfo {title}
  {Experimental observation of the {Aubry} transition in two-dimensional
  colloidal monolayers},\ }\href {https://doi.org/10.1103/PhysRevX.8.011050}
  {\textcolor{black}{\bibfield  {journal} {\bibinfo  {journal} {Phys. Rev. X}\
  }\textbf {\bibinfo {volume} {8}},\ \bibinfo {pages} {011050} (\bibinfo {year}
  {2018})}}\BibitemShut {NoStop}%
\bibitem [{\citenamefont {Mikhael}\ \emph {et~al.}(2008)\citenamefont
  {Mikhael}, \citenamefont {Roth}, \citenamefont {Helden},\ and\ \citenamefont
  {Bechinger}}]{mikhael2008}%
  \BibitemOpen
  \bibfield  {author} {\bibinfo {author} {\bibfnamefont {J.}~\bibnamefont
  {Mikhael}}, \bibinfo {author} {\bibfnamefont {J.}~\bibnamefont {Roth}},
  \bibinfo {author} {\bibfnamefont {L.}~\bibnamefont {Helden}},\ and\ \bibinfo
  {author} {\bibfnamefont {C.}~\bibnamefont {Bechinger}},\ }\bibfield  {title}
  {\bibinfo {title} {Archimedean-like tiling on decagonal quasicrystalline
  surfaces},\ }\href {https://doi.org/10.1038/nature07074}
  {\textcolor{black}{\bibfield  {journal} {\bibinfo  {journal} {Nature}\
  }\textbf {\bibinfo {volume} {454}},\ \bibinfo {pages} {501} (\bibinfo {year}
  {2008})}}\BibitemShut {NoStop}%
\bibitem [{\citenamefont {Mikhael}\ \emph {et~al.}(2010)\citenamefont
  {Mikhael}, \citenamefont {Schmiedeberg}, \citenamefont {Rausch},
  \citenamefont {Roth}, \citenamefont {Stark},\ and\ \citenamefont
  {Bechinger}}]{mikhael2010}%
  \BibitemOpen
  \bibfield  {author} {\bibinfo {author} {\bibfnamefont {J.}~\bibnamefont
  {Mikhael}}, \bibinfo {author} {\bibfnamefont {M.}~\bibnamefont
  {Schmiedeberg}}, \bibinfo {author} {\bibfnamefont {S.}~\bibnamefont
  {Rausch}}, \bibinfo {author} {\bibfnamefont {J.}~\bibnamefont {Roth}},
  \bibinfo {author} {\bibfnamefont {H.}~\bibnamefont {Stark}},\ and\ \bibinfo
  {author} {\bibfnamefont {C.}~\bibnamefont {Bechinger}},\ }\bibfield  {title}
  {\bibinfo {title} {Proliferation of anomalous symmetries in colloidal
  monolayers subjected to quasiperiodic light fields},\ }\href
  {https://doi.org/10.1073/pnas.0913051107} {\textcolor{black}{\bibfield
  {journal} {\bibinfo  {journal} {Proc. Natl. Acad. Sci. USA}\ }\textbf
  {\bibinfo {volume} {107}},\ \bibinfo {pages} {7214} (\bibinfo {year}
  {2010})}}\BibitemShut {NoStop}%
\bibitem [{\citenamefont {Bylinskii}\ \emph {et~al.}(2016)\citenamefont
  {Bylinskii}, \citenamefont {Gangloff}, \citenamefont {Counts},\ and\
  \citenamefont {Vuleti{\'c}}}]{bylinskii2016}%
  \BibitemOpen
  \bibfield  {author} {\bibinfo {author} {\bibfnamefont {A.}~\bibnamefont
  {Bylinskii}}, \bibinfo {author} {\bibfnamefont {D.}~\bibnamefont {Gangloff}},
  \bibinfo {author} {\bibfnamefont {I.}~\bibnamefont {Counts}},\ and\ \bibinfo
  {author} {\bibfnamefont {V.}~\bibnamefont {Vuleti{\'c}}},\ }\bibfield
  {title} {\bibinfo {title} {Observation of {Aubry}-type transition in finite
  atom chains via friction},\ }\href {https://doi.org/10.1038/nmat4601}
  {\textcolor{black}{\bibfield  {journal} {\bibinfo  {journal} {Nat. Mater.}\
  }\textbf {\bibinfo {volume} {15}},\ \bibinfo {pages} {717} (\bibinfo {year}
  {2016})}}\BibitemShut {NoStop}%
\bibitem [{\citenamefont {Vanossi}\ \emph {et~al.}(2012)\citenamefont
  {Vanossi}, \citenamefont {Manini},\ and\ \citenamefont
  {Tosatti}}]{vanossi2012}%
  \BibitemOpen
  \bibfield  {author} {\bibinfo {author} {\bibfnamefont {A.}~\bibnamefont
  {Vanossi}}, \bibinfo {author} {\bibfnamefont {N.}~\bibnamefont {Manini}},\
  and\ \bibinfo {author} {\bibfnamefont {E.}~\bibnamefont {Tosatti}},\
  }\bibfield  {title} {\bibinfo {title} {Static and dynamic friction in sliding
  colloidal monolayers},\ }\href {https://doi.org/10.1073/pnas.1213930109}
  {\textcolor{black}{\bibfield  {journal} {\bibinfo  {journal} {Proc. Natl.
  Acad. Sci. USA}\ }\textbf {\bibinfo {volume} {109}},\ \bibinfo {pages}
  {16429} (\bibinfo {year} {2012})}}\BibitemShut {NoStop}%
\bibitem [{\citenamefont {Mandelli}\ \emph
  {et~al.}(2015{\natexlab{a}})\citenamefont {Mandelli}, \citenamefont
  {Vanossi}, \citenamefont {Invernizzi}, \citenamefont {Paronuzzi},
  \citenamefont {Manini},\ and\ \citenamefont {Tosatti}}]{mandelli2015prb}%
  \BibitemOpen
  \bibfield  {author} {\bibinfo {author} {\bibfnamefont {D.}~\bibnamefont
  {Mandelli}}, \bibinfo {author} {\bibfnamefont {A.}~\bibnamefont {Vanossi}},
  \bibinfo {author} {\bibfnamefont {M.}~\bibnamefont {Invernizzi}}, \bibinfo
  {author} {\bibfnamefont {S.}~\bibnamefont {Paronuzzi}}, \bibinfo {author}
  {\bibfnamefont {N.}~\bibnamefont {Manini}},\ and\ \bibinfo {author}
  {\bibfnamefont {E.}~\bibnamefont {Tosatti}},\ }\bibfield  {title} {\bibinfo
  {title} {Superlubric-pinned transition in sliding incommensurate colloidal
  monolayers},\ }\href {https://doi.org/10.1103/PhysRevB.92.134306}
  {\textcolor{black}{\bibfield  {journal} {\bibinfo  {journal} {Phys. Rev. B}\
  }\textbf {\bibinfo {volume} {92}},\ \bibinfo {pages} {134306} (\bibinfo
  {year} {2015}{\natexlab{a}})}}\BibitemShut {NoStop}%
\bibitem [{\citenamefont {Mandelli}\ \emph
  {et~al.}(2015{\natexlab{b}})\citenamefont {Mandelli}, \citenamefont
  {Vanossi}, \citenamefont {Manini},\ and\ \citenamefont
  {Tosatti}}]{mandelli2015prl}%
  \BibitemOpen
  \bibfield  {author} {\bibinfo {author} {\bibfnamefont {D.}~\bibnamefont
  {Mandelli}}, \bibinfo {author} {\bibfnamefont {A.}~\bibnamefont {Vanossi}},
  \bibinfo {author} {\bibfnamefont {N.}~\bibnamefont {Manini}},\ and\ \bibinfo
  {author} {\bibfnamefont {E.}~\bibnamefont {Tosatti}},\ }\bibfield  {title}
  {\bibinfo {title} {Friction boosted by equilibrium misalignment of
  incommensurate two-dimensional colloid monolayers},\ }\href
  {https://doi.org/10.1103/PhysRevLett.114.108302} {\textcolor{black}{\bibfield
   {journal} {\bibinfo  {journal} {Phys. Rev. Lett.}\ }\textbf {\bibinfo
  {volume} {114}},\ \bibinfo {pages} {108302} (\bibinfo {year}
  {2015}{\natexlab{b}})}}\BibitemShut {NoStop}%
\bibitem [{\citenamefont {Mandelli}\ \emph {et~al.}(2017)\citenamefont
  {Mandelli}, \citenamefont {Vanossi}, \citenamefont {Manini},\ and\
  \citenamefont {Tosatti}}]{mandelli2017}%
  \BibitemOpen
  \bibfield  {author} {\bibinfo {author} {\bibfnamefont {D.}~\bibnamefont
  {Mandelli}}, \bibinfo {author} {\bibfnamefont {A.}~\bibnamefont {Vanossi}},
  \bibinfo {author} {\bibfnamefont {N.}~\bibnamefont {Manini}},\ and\ \bibinfo
  {author} {\bibfnamefont {E.}~\bibnamefont {Tosatti}},\ }\bibfield  {title}
  {\bibinfo {title} {Finite-temperature phase diagram and critical point of the
  {Aubry} pinned-sliding transition in a two-dimensional monolayer},\ }\href
  {https://doi.org/10.1103/PhysRevB.95.245403} {\textcolor{black}{\bibfield
  {journal} {\bibinfo  {journal} {Phys. Rev. B}\ }\textbf {\bibinfo {volume}
  {95}},\ \bibinfo {pages} {245403} (\bibinfo {year} {2017})}}\BibitemShut
  {NoStop}%
\bibitem [{\citenamefont {Cao}\ \emph {et~al.}(2022)\citenamefont {Cao},
  \citenamefont {Silva}, \citenamefont {Panizon}, \citenamefont {Vanossi},
  \citenamefont {Manini}, \citenamefont {Tosatti},\ and\ \citenamefont
  {Bechinger}}]{cao2022}%
  \BibitemOpen
  \bibfield  {author} {\bibinfo {author} {\bibfnamefont {X.}~\bibnamefont
  {Cao}}, \bibinfo {author} {\bibfnamefont {A.}~\bibnamefont {Silva}}, \bibinfo
  {author} {\bibfnamefont {E.}~\bibnamefont {Panizon}}, \bibinfo {author}
  {\bibfnamefont {A.}~\bibnamefont {Vanossi}}, \bibinfo {author} {\bibfnamefont
  {N.}~\bibnamefont {Manini}}, \bibinfo {author} {\bibfnamefont
  {E.}~\bibnamefont {Tosatti}},\ and\ \bibinfo {author} {\bibfnamefont
  {C.}~\bibnamefont {Bechinger}},\ }\bibfield  {title} {\bibinfo {title}
  {Moir{\'e}-pattern evolution couples rotational and translational friction at
  crystalline interfaces},\ }\href {https://doi.org/10.1103/PhysRevX.12.021059}
  {\textcolor{black}{\bibfield  {journal} {\bibinfo  {journal} {Phys. Rev. X}\
  }\textbf {\bibinfo {volume} {12}},\ \bibinfo {pages} {021059} (\bibinfo
  {year} {2022})}}\BibitemShut {NoStop}%
\bibitem [{\citenamefont {Panizon}\ \emph {et~al.}(2023)\citenamefont
  {Panizon}, \citenamefont {Silva}, \citenamefont {Cao}, \citenamefont {Wang},
  \citenamefont {Bechinger}, \citenamefont {Vanossi}, \citenamefont {Tosatti},\
  and\ \citenamefont {Manini}}]{panizon2023}%
  \BibitemOpen
  \bibfield  {author} {\bibinfo {author} {\bibfnamefont {E.}~\bibnamefont
  {Panizon}}, \bibinfo {author} {\bibfnamefont {A.}~\bibnamefont {Silva}},
  \bibinfo {author} {\bibfnamefont {X.}~\bibnamefont {Cao}}, \bibinfo {author}
  {\bibfnamefont {J.}~\bibnamefont {Wang}}, \bibinfo {author} {\bibfnamefont
  {C.}~\bibnamefont {Bechinger}}, \bibinfo {author} {\bibfnamefont
  {A.}~\bibnamefont {Vanossi}}, \bibinfo {author} {\bibfnamefont
  {E.}~\bibnamefont {Tosatti}},\ and\ \bibinfo {author} {\bibfnamefont
  {N.}~\bibnamefont {Manini}},\ }\bibfield  {title} {\bibinfo {title}
  {Frictionless nanohighways on crystalline surfaces},\ }\href
  {https://doi.org/10.1039/D2NR04532J} {\textcolor{black}{\bibfield  {journal}
  {\bibinfo  {journal} {Nanoscale}\ }\textbf {\bibinfo {volume} {15}},\
  \bibinfo {pages} {1299} (\bibinfo {year} {2023})}}\BibitemShut {NoStop}%
\bibitem [{\citenamefont {Han}\ \emph {et~al.}(2026)\citenamefont {Han},
  \citenamefont {Wang}, \citenamefont {Silva}, \citenamefont {Vanossi},
  \citenamefont {Chen}, \citenamefont {Manini}, \citenamefont {Santoro},\ and\
  \citenamefont {Tosatti}}]{han2026}%
  \BibitemOpen
  \bibfield  {author} {\bibinfo {author} {\bibfnamefont {D.}~\bibnamefont
  {Han}}, \bibinfo {author} {\bibfnamefont {J.}~\bibnamefont {Wang}}, \bibinfo
  {author} {\bibfnamefont {A.}~\bibnamefont {Silva}}, \bibinfo {author}
  {\bibfnamefont {A.}~\bibnamefont {Vanossi}}, \bibinfo {author} {\bibfnamefont
  {Y.}~\bibnamefont {Chen}}, \bibinfo {author} {\bibfnamefont {N.}~\bibnamefont
  {Manini}}, \bibinfo {author} {\bibfnamefont {G.~E.}\ \bibnamefont
  {Santoro}},\ and\ \bibinfo {author} {\bibfnamefont {E.}~\bibnamefont
  {Tosatti}},\ }\bibfield  {title} {\bibinfo {title} {Superlubric to
  pinned/locked transition at quasi-crystal interfaces},\ }\href
  {https://doi.org/10.1016/j.triboint.2026.112223} {\textcolor{black}{\bibfield
   {journal} {\bibinfo  {journal} {Tribol. Int.}\ }\textbf {\bibinfo {volume}
  {223}},\ \bibinfo {pages} {112223} (\bibinfo {year} {2026})}}\BibitemShut
  {NoStop}%
\bibitem [{\citenamefont {Liao}\ \emph {et~al.}(2022)\citenamefont {Liao},
  \citenamefont {Nicolini}, \citenamefont {Du}, \citenamefont {Yuan},
  \citenamefont {Wang}, \citenamefont {Yu}, \citenamefont {Tang}, \citenamefont
  {Cheng}, \citenamefont {Watanabe}, \citenamefont {Taniguchi}, \citenamefont
  {Gu}, \citenamefont {Claerbout}, \citenamefont {Silva}, \citenamefont
  {Kramer}, \citenamefont {Polcar}, \citenamefont {Yang}, \citenamefont {Shi},\
  and\ \citenamefont {Zhang}}]{liao2022}%
  \BibitemOpen
  \bibfield  {author} {\bibinfo {author} {\bibfnamefont {M.}~\bibnamefont
  {Liao}}, \bibinfo {author} {\bibfnamefont {P.}~\bibnamefont {Nicolini}},
  \bibinfo {author} {\bibfnamefont {L.}~\bibnamefont {Du}}, \bibinfo {author}
  {\bibfnamefont {J.}~\bibnamefont {Yuan}}, \bibinfo {author} {\bibfnamefont
  {S.}~\bibnamefont {Wang}}, \bibinfo {author} {\bibfnamefont {H.}~\bibnamefont
  {Yu}}, \bibinfo {author} {\bibfnamefont {J.}~\bibnamefont {Tang}}, \bibinfo
  {author} {\bibfnamefont {P.}~\bibnamefont {Cheng}}, \bibinfo {author}
  {\bibfnamefont {K.}~\bibnamefont {Watanabe}}, \bibinfo {author}
  {\bibfnamefont {T.}~\bibnamefont {Taniguchi}}, \bibinfo {author}
  {\bibfnamefont {L.}~\bibnamefont {Gu}}, \bibinfo {author} {\bibfnamefont
  {V.~E.~P.}\ \bibnamefont {Claerbout}}, \bibinfo {author} {\bibfnamefont
  {A.}~\bibnamefont {Silva}}, \bibinfo {author} {\bibfnamefont
  {D.}~\bibnamefont {Kramer}}, \bibinfo {author} {\bibfnamefont
  {T.}~\bibnamefont {Polcar}}, \bibinfo {author} {\bibfnamefont
  {R.}~\bibnamefont {Yang}}, \bibinfo {author} {\bibfnamefont {D.}~\bibnamefont
  {Shi}},\ and\ \bibinfo {author} {\bibfnamefont {G.}~\bibnamefont {Zhang}},\
  }\bibfield  {title} {\bibinfo {title} {Ultra-low friction and edge-pinning
  effect in large-lattice-mismatch van der {W}aals heterostructures},\ }\href
  {https://doi.org/10.1038/s41563-021-01058-4} {\textcolor{black}{\bibfield
  {journal} {\bibinfo  {journal} {Nat. Mater.}\ }\textbf {\bibinfo {volume}
  {21}},\ \bibinfo {pages} {47} (\bibinfo {year} {2022})}}\BibitemShut
  {NoStop}%
\bibitem [{\citenamefont {Silva}\ \emph {et~al.}(2024)\citenamefont {Silva},
  \citenamefont {Gao}, \citenamefont {Gianetti}, \citenamefont {Guerra},
  \citenamefont {Manini}, \citenamefont {Vanossi}, \citenamefont {Urbakh},\
  and\ \citenamefont {Hod}}]{silva2024}%
  \BibitemOpen
  \bibfield  {author} {\bibinfo {author} {\bibfnamefont {A.}~\bibnamefont
  {Silva}}, \bibinfo {author} {\bibfnamefont {X.}~\bibnamefont {Gao}}, \bibinfo
  {author} {\bibfnamefont {M.~M.}\ \bibnamefont {Gianetti}}, \bibinfo {author}
  {\bibfnamefont {R.}~\bibnamefont {Guerra}}, \bibinfo {author} {\bibfnamefont
  {N.}~\bibnamefont {Manini}}, \bibinfo {author} {\bibfnamefont
  {A.}~\bibnamefont {Vanossi}}, \bibinfo {author} {\bibfnamefont
  {M.}~\bibnamefont {Urbakh}},\ and\ \bibinfo {author} {\bibfnamefont
  {O.}~\bibnamefont {Hod}},\ }\bibfield  {title} {\bibinfo {title} {Emerging
  chirality and moir{\'e} dynamics in twisted layered material
  heterostructures},\ }\href {https://doi.org/10.1021/acsnano.4c05022}
  {\textcolor{black}{\bibfield  {journal} {\bibinfo  {journal} {ACS Nano}\
  }\textbf {\bibinfo {volume} {18}},\ \bibinfo {pages} {30957} (\bibinfo {year}
  {2024})}}\BibitemShut {NoStop}%
\bibitem [{\citenamefont {Sharp}\ \emph {et~al.}(2016)\citenamefont {Sharp},
  \citenamefont {Pastewka},\ and\ \citenamefont {Robbins}}]{sharp2016}%
  \BibitemOpen
  \bibfield  {author} {\bibinfo {author} {\bibfnamefont {T.~A.}\ \bibnamefont
  {Sharp}}, \bibinfo {author} {\bibfnamefont {L.}~\bibnamefont {Pastewka}},\
  and\ \bibinfo {author} {\bibfnamefont {M.~O.}\ \bibnamefont {Robbins}},\
  }\bibfield  {title} {\bibinfo {title} {Elasticity limits structural
  superlubricity in large contacts},\ }\href
  {https://doi.org/10.1103/PhysRevB.93.121402} {\textcolor{black}{\bibfield
  {journal} {\bibinfo  {journal} {Phys. Rev. B}\ }\textbf {\bibinfo {volume}
  {93}},\ \bibinfo {pages} {121402(R)} (\bibinfo {year} {2016})}}\BibitemShut
  {NoStop}%
\bibitem [{\citenamefont {Johnson}(1985)}]{johnson1985}%
  \BibitemOpen
  \bibfield  {author} {\bibinfo {author} {\bibfnamefont {K.~L.}\ \bibnamefont
  {Johnson}},\ }\href {https://doi.org/10.1017/CBO9781139171731}
  {\textcolor{black}{\emph {\bibinfo {title} {Contact Mechanics}}}}\ (\bibinfo
  {publisher} {Cambridge University Press},\ \bibinfo {address} {Cambridge},\
  \bibinfo {year} {1985})\BibitemShut {NoStop}%
\bibitem [{\citenamefont {Thompson}\ \emph {et~al.}(2022)\citenamefont
  {Thompson}, \citenamefont {Aktulga}, \citenamefont {Berger}, \citenamefont
  {Bolintineanu}, \citenamefont {Brown}, \citenamefont {Crozier}, \citenamefont
  {in~'t Veld}, \citenamefont {Kohlmeyer}, \citenamefont {Moore}, \citenamefont
  {Nguyen}, \citenamefont {Shan}, \citenamefont {Stevens}, \citenamefont
  {Tranchida}, \citenamefont {Trott},\ and\ \citenamefont
  {Plimpton}}]{lammps2022}%
  \BibitemOpen
  \bibfield  {author} {\bibinfo {author} {\bibfnamefont {A.~P.}\ \bibnamefont
  {Thompson}}, \bibinfo {author} {\bibfnamefont {H.~M.}\ \bibnamefont
  {Aktulga}}, \bibinfo {author} {\bibfnamefont {R.}~\bibnamefont {Berger}},
  \bibinfo {author} {\bibfnamefont {D.~S.}\ \bibnamefont {Bolintineanu}},
  \bibinfo {author} {\bibfnamefont {W.~M.}\ \bibnamefont {Brown}}, \bibinfo
  {author} {\bibfnamefont {P.~S.}\ \bibnamefont {Crozier}}, \bibinfo {author}
  {\bibfnamefont {P.~J.}\ \bibnamefont {in~'t Veld}}, \bibinfo {author}
  {\bibfnamefont {A.}~\bibnamefont {Kohlmeyer}}, \bibinfo {author}
  {\bibfnamefont {S.~G.}\ \bibnamefont {Moore}}, \bibinfo {author}
  {\bibfnamefont {T.~D.}\ \bibnamefont {Nguyen}}, \bibinfo {author}
  {\bibfnamefont {R.}~\bibnamefont {Shan}}, \bibinfo {author} {\bibfnamefont
  {M.~J.}\ \bibnamefont {Stevens}}, \bibinfo {author} {\bibfnamefont
  {J.}~\bibnamefont {Tranchida}}, \bibinfo {author} {\bibfnamefont
  {C.}~\bibnamefont {Trott}},\ and\ \bibinfo {author} {\bibfnamefont {S.~J.}\
  \bibnamefont {Plimpton}},\ }\bibfield  {title} {\bibinfo {title} {{LAMMPS} --
  a flexible simulation tool for particle-based materials modeling at the
  atomic, meso, and continuum scales},\ }\href
  {https://doi.org/10.1016/j.cpc.2021.108171} {\textcolor{black}{\bibfield
  {journal} {\bibinfo  {journal} {Comput. Phys. Commun.}\ }\textbf {\bibinfo
  {volume} {271}},\ \bibinfo {pages} {108171} (\bibinfo {year}
  {2022})}}\BibitemShut {NoStop}%
\bibitem [{\citenamefont {Manini}\ \emph {et~al.}(2025)\citenamefont {Manini},
  \citenamefont {Forzanini}, \citenamefont {Pagano}, \citenamefont
  {Bellagente}, \citenamefont {Colombo}, \citenamefont {Bertazioli},
  \citenamefont {Salvalaggio}, \citenamefont {Vanossi}, \citenamefont
  {Vanossi}, \citenamefont {Panizon}, \citenamefont {Tosatti},\ and\
  \citenamefont {Santoro}}]{prl2025}%
  \BibitemOpen
  \bibfield  {author} {\bibinfo {author} {\bibfnamefont {N.}~\bibnamefont
  {Manini}}, \bibinfo {author} {\bibfnamefont {M.}~\bibnamefont {Forzanini}},
  \bibinfo {author} {\bibfnamefont {S.}~\bibnamefont {Pagano}}, \bibinfo
  {author} {\bibfnamefont {M.}~\bibnamefont {Bellagente}}, \bibinfo {author}
  {\bibfnamefont {M.}~\bibnamefont {Colombo}}, \bibinfo {author} {\bibfnamefont
  {D.}~\bibnamefont {Bertazioli}}, \bibinfo {author} {\bibfnamefont
  {T.}~\bibnamefont {Salvalaggio}}, \bibinfo {author} {\bibfnamefont
  {A.}~\bibnamefont {Vanossi}}, \bibinfo {author} {\bibfnamefont
  {D.}~\bibnamefont {Vanossi}}, \bibinfo {author} {\bibfnamefont
  {E.}~\bibnamefont {Panizon}}, \bibinfo {author} {\bibfnamefont
  {E.}~\bibnamefont {Tosatti}},\ and\ \bibinfo {author} {\bibfnamefont {G.~E.}\
  \bibnamefont {Santoro}},\ }\bibfield  {title} {\bibinfo {title} {Striped
  twisted state in the orientational epitaxy on quasicrystals},\ }\href
  {https://doi.org/10.1103/PhysRevLett.134.066202} {\textcolor{black}{\bibfield
   {journal} {\bibinfo  {journal} {Phys. Rev. Lett.}\ }\textbf {\bibinfo
  {volume} {134}},\ \bibinfo {pages} {066202} (\bibinfo {year}
  {2025})}}\BibitemShut {NoStop}%
\bibitem [{\citenamefont {Cao}\ \emph {et~al.}(2019)\citenamefont {Cao},
  \citenamefont {Panizon}, \citenamefont {Vanossi}, \citenamefont {Manini},\
  and\ \citenamefont {Bechinger}}]{cao2019}%
  \BibitemOpen
  \bibfield  {author} {\bibinfo {author} {\bibfnamefont {X.}~\bibnamefont
  {Cao}}, \bibinfo {author} {\bibfnamefont {E.}~\bibnamefont {Panizon}},
  \bibinfo {author} {\bibfnamefont {A.}~\bibnamefont {Vanossi}}, \bibinfo
  {author} {\bibfnamefont {N.}~\bibnamefont {Manini}},\ and\ \bibinfo {author}
  {\bibfnamefont {C.}~\bibnamefont {Bechinger}},\ }\bibfield  {title} {\bibinfo
  {title} {Orientational and directional locking of colloidal clusters driven
  across periodic surfaces},\ }\href
  {https://doi.org/10.1038/s41567-019-0515-7} {\textcolor{black}{\bibfield
  {journal} {\bibinfo  {journal} {Nat. Phys.}\ }\textbf {\bibinfo {volume}
  {15}},\ \bibinfo {pages} {776} (\bibinfo {year} {2019})}}\BibitemShut
  {NoStop}%
\bibitem [{\citenamefont {Cao}\ \emph {et~al.}(2021)\citenamefont {Cao},
  \citenamefont {Panizon}, \citenamefont {Vanossi}, \citenamefont {Manini},
  \citenamefont {Tosatti},\ and\ \citenamefont {Bechinger}}]{cao2021}%
  \BibitemOpen
  \bibfield  {author} {\bibinfo {author} {\bibfnamefont {X.}~\bibnamefont
  {Cao}}, \bibinfo {author} {\bibfnamefont {E.}~\bibnamefont {Panizon}},
  \bibinfo {author} {\bibfnamefont {A.}~\bibnamefont {Vanossi}}, \bibinfo
  {author} {\bibfnamefont {N.}~\bibnamefont {Manini}}, \bibinfo {author}
  {\bibfnamefont {E.}~\bibnamefont {Tosatti}},\ and\ \bibinfo {author}
  {\bibfnamefont {C.}~\bibnamefont {Bechinger}},\ }\bibfield  {title} {\bibinfo
  {title} {Pervasive orientational and directional locking at geometrically
  heterogeneous sliding interfaces},\ }\href
  {https://doi.org/10.1103/PhysRevE.103.012606} {\textcolor{black}{\bibfield
  {journal} {\bibinfo  {journal} {Phys. Rev. E}\ }\textbf {\bibinfo {volume}
  {103}},\ \bibinfo {pages} {012606} (\bibinfo {year} {2021})}}\BibitemShut
  {NoStop}%
\bibitem [{\citenamefont {Silva}(2026{\natexlab{a}})}]{approxcell}%
  \BibitemOpen
  \bibfield  {author} {\bibinfo {author} {\bibfnamefont {A.}~\bibnamefont
  {Silva}},\ }\bibfield  {title} {\bibinfo {title} {Periodic approximants of
  incommensurate and quasicrystalline overlayers: exact search, strain--size
  laws, and the energy cost of the cell}} (\bibinfo {year}
  {2026}{\natexlab{a}}),\ \bibinfo {note} {in preparation}\BibitemShut
  {NoStop}%
\bibitem [{\citenamefont {Greene}(1979)}]{greene1979}%
  \BibitemOpen
  \bibfield  {author} {\bibinfo {author} {\bibfnamefont {J.~M.}\ \bibnamefont
  {Greene}},\ }\bibfield  {title} {\bibinfo {title} {A method for determining a
  stochastic transition},\ }\href {https://doi.org/10.1063/1.524170}
  {\textcolor{black}{\bibfield  {journal} {\bibinfo  {journal} {J. Math.
  Phys.}\ }\textbf {\bibinfo {volume} {20}},\ \bibinfo {pages} {1183} (\bibinfo
  {year} {1979})}}\BibitemShut {NoStop}%
\bibitem [{\citenamefont {Silva}\ \emph {et~al.}(2020)\citenamefont {Silva},
  \citenamefont {Claerbout}, \citenamefont {Polcar}, \citenamefont {Kramer},\
  and\ \citenamefont {Nicolini}}]{silva2020}%
  \BibitemOpen
  \bibfield  {author} {\bibinfo {author} {\bibfnamefont {A.}~\bibnamefont
  {Silva}}, \bibinfo {author} {\bibfnamefont {V.~E.~P.}\ \bibnamefont
  {Claerbout}}, \bibinfo {author} {\bibfnamefont {T.}~\bibnamefont {Polcar}},
  \bibinfo {author} {\bibfnamefont {D.}~\bibnamefont {Kramer}},\ and\ \bibinfo
  {author} {\bibfnamefont {P.}~\bibnamefont {Nicolini}},\ }\bibfield  {title}
  {\bibinfo {title} {Exploring the stability of twisted van der {W}aals
  heterostructures},\ }\href {https://doi.org/10.1021/acsami.0c13971}
  {\textcolor{black}{\bibfield  {journal} {\bibinfo  {journal} {ACS Appl.
  Mater. Interfaces}\ }\textbf {\bibinfo {volume} {12}},\ \bibinfo {pages}
  {45214} (\bibinfo {year} {2020})}}\BibitemShut {NoStop}%
\bibitem [{\citenamefont {Liao}\ \emph {et~al.}(2023)\citenamefont {Liao},
  \citenamefont {Silva}, \citenamefont {Du}, \citenamefont {Nicolini},
  \citenamefont {Claerbout}, \citenamefont {Kramer}, \citenamefont {Yang},
  \citenamefont {Shi}, \citenamefont {Polcar},\ and\ \citenamefont
  {Zhang}}]{liao2023}%
  \BibitemOpen
  \bibfield  {author} {\bibinfo {author} {\bibfnamefont {M.}~\bibnamefont
  {Liao}}, \bibinfo {author} {\bibfnamefont {A.}~\bibnamefont {Silva}},
  \bibinfo {author} {\bibfnamefont {L.}~\bibnamefont {Du}}, \bibinfo {author}
  {\bibfnamefont {P.}~\bibnamefont {Nicolini}}, \bibinfo {author}
  {\bibfnamefont {V.~E.~P.}\ \bibnamefont {Claerbout}}, \bibinfo {author}
  {\bibfnamefont {D.}~\bibnamefont {Kramer}}, \bibinfo {author} {\bibfnamefont
  {R.}~\bibnamefont {Yang}}, \bibinfo {author} {\bibfnamefont {D.}~\bibnamefont
  {Shi}}, \bibinfo {author} {\bibfnamefont {T.}~\bibnamefont {Polcar}},\ and\
  \bibinfo {author} {\bibfnamefont {G.}~\bibnamefont {Zhang}},\ }\bibfield
  {title} {\bibinfo {title} {Twisting dynamics of large lattice-mismatch van
  der {W}aals heterostructures},\ }\href
  {https://doi.org/10.1021/acsami.3c00558} {\textcolor{black}{\bibfield
  {journal} {\bibinfo  {journal} {ACS Appl. Mater. Interfaces}\ }\textbf
  {\bibinfo {volume} {15}},\ \bibinfo {pages} {19616} (\bibinfo {year}
  {2023})}}\BibitemShut {NoStop}%
\bibitem [{\citenamefont {Guerra}\ \emph {et~al.}(2017)\citenamefont {Guerra},
  \citenamefont {van Wijk}, \citenamefont {Vanossi}, \citenamefont {Fasolino},\
  and\ \citenamefont {Tosatti}}]{guerra2017}%
  \BibitemOpen
  \bibfield  {author} {\bibinfo {author} {\bibfnamefont {R.}~\bibnamefont
  {Guerra}}, \bibinfo {author} {\bibfnamefont {M.}~\bibnamefont {van Wijk}},
  \bibinfo {author} {\bibfnamefont {A.}~\bibnamefont {Vanossi}}, \bibinfo
  {author} {\bibfnamefont {A.}~\bibnamefont {Fasolino}},\ and\ \bibinfo
  {author} {\bibfnamefont {E.}~\bibnamefont {Tosatti}},\ }\bibfield  {title}
  {\bibinfo {title} {Graphene on h-{BN}: to align or not to align?},\ }\href
  {https://doi.org/10.1039/C7NR02352A} {\textcolor{black}{\bibfield  {journal}
  {\bibinfo  {journal} {Nanoscale}\ }\textbf {\bibinfo {volume} {9}},\ \bibinfo
  {pages} {8799} (\bibinfo {year} {2017})}}\BibitemShut {NoStop}%
\bibitem [{\citenamefont {Henkelman}\ \emph {et~al.}(2000)\citenamefont
  {Henkelman}, \citenamefont {Uberuaga},\ and\ \citenamefont
  {J{\'o}nsson}}]{henkelman2000}%
  \BibitemOpen
  \bibfield  {author} {\bibinfo {author} {\bibfnamefont {G.}~\bibnamefont
  {Henkelman}}, \bibinfo {author} {\bibfnamefont {B.~P.}\ \bibnamefont
  {Uberuaga}},\ and\ \bibinfo {author} {\bibfnamefont {H.}~\bibnamefont
  {J{\'o}nsson}},\ }\bibfield  {title} {\bibinfo {title} {A climbing image
  nudged elastic band method for finding saddle points and minimum energy
  paths},\ }\href {https://doi.org/10.1063/1.1329672}
  {\textcolor{black}{\bibfield  {journal} {\bibinfo  {journal} {J. Chem.
  Phys.}\ }\textbf {\bibinfo {volume} {113}},\ \bibinfo {pages} {9901}
  (\bibinfo {year} {2000})}}\BibitemShut {NoStop}%
\bibitem [{\citenamefont {Schmiedeberg}\ and\ \citenamefont
  {Stark}(2008)}]{schmiedeberg2008}%
  \BibitemOpen
  \bibfield  {author} {\bibinfo {author} {\bibfnamefont {M.}~\bibnamefont
  {Schmiedeberg}}\ and\ \bibinfo {author} {\bibfnamefont {H.}~\bibnamefont
  {Stark}},\ }\bibfield  {title} {\bibinfo {title} {Colloidal ordering on a
  {2D} quasicrystalline substrate},\ }\href
  {https://doi.org/10.1103/PhysRevLett.101.218302} {\textcolor{black}{\bibfield
   {journal} {\bibinfo  {journal} {Phys. Rev. Lett.}\ }\textbf {\bibinfo
  {volume} {101}},\ \bibinfo {pages} {218302} (\bibinfo {year}
  {2008})}}\BibitemShut {NoStop}%
\bibitem [{\citenamefont {Silva}(2026{\natexlab{b}})}]{flake2026}%
  \BibitemOpen
  \bibfield  {author} {\bibinfo {author} {\bibfnamefont {A.}~\bibnamefont
  {Silva}},\ }\href@noop {} {\textcolor{black}{\bibinfo {title} {{FLAKE}:
  {F}riction and {L}attice {A}nalysis of {K}inetics and {E}nergetics of rigid
  {2D} clusters on crystalline substrates}}} (\bibinfo {year}
  {2026}{\natexlab{b}}),\ \bibinfo {note} {code:
  \url{https://github.com/LamaKing/flake_rigid}},\ \Eprint
  {https://arxiv.org/abs/2611.01805} {arXiv:2611.01805} \BibitemShut {NoStop}%
\bibitem [{\citenamefont {Silva}(2026{\natexlab{c}})}]{zenodo_fixsubstrate}%
  \BibitemOpen
  \bibfield  {author} {\bibinfo {author} {\bibfnamefont {A.}~\bibnamefont
  {Silva}},\ }\href {https://doi.org/10.5281/zenodo.25255368}
  {\textcolor{black}{\bibinfo {title} {fix substrate: reference implementation,
  validation, benchmarks and application inputs, version 1.0}}},\ \bibinfo
  {howpublished} {Zenodo} (\bibinfo {year} {2026}{\natexlab{c}})\BibitemShut
  {NoStop}%
\bibitem [{\citenamefont {Lee}\ \emph {et~al.}(2008)\citenamefont {Lee},
  \citenamefont {Wei}, \citenamefont {Kysar},\ and\ \citenamefont
  {Hone}}]{lee2008}%
  \BibitemOpen
  \bibfield  {author} {\bibinfo {author} {\bibfnamefont {C.}~\bibnamefont
  {Lee}}, \bibinfo {author} {\bibfnamefont {X.}~\bibnamefont {Wei}}, \bibinfo
  {author} {\bibfnamefont {J.~W.}\ \bibnamefont {Kysar}},\ and\ \bibinfo
  {author} {\bibfnamefont {J.}~\bibnamefont {Hone}},\ }\bibfield  {title}
  {\bibinfo {title} {Measurement of the elastic properties and intrinsic
  strength of monolayer graphene},\ }\href
  {https://doi.org/10.1126/science.1157996} {\textcolor{black}{\bibfield
  {journal} {\bibinfo  {journal} {Science}\ }\textbf {\bibinfo {volume}
  {321}},\ \bibinfo {pages} {385} (\bibinfo {year} {2008})}}\BibitemShut
  {NoStop}%
\bibitem [{\citenamefont {Bertolazzi}\ \emph {et~al.}(2011)\citenamefont
  {Bertolazzi}, \citenamefont {Brivio},\ and\ \citenamefont
  {Kis}}]{bertolazzi2011}%
  \BibitemOpen
  \bibfield  {author} {\bibinfo {author} {\bibfnamefont {S.}~\bibnamefont
  {Bertolazzi}}, \bibinfo {author} {\bibfnamefont {J.}~\bibnamefont {Brivio}},\
  and\ \bibinfo {author} {\bibfnamefont {A.}~\bibnamefont {Kis}},\ }\bibfield
  {title} {\bibinfo {title} {Stretching and breaking of ultrathin {MoS$_2$}},\
  }\href {https://doi.org/10.1021/nn203879f} {\textcolor{black}{\bibfield
  {journal} {\bibinfo  {journal} {ACS Nano}\ }\textbf {\bibinfo {volume} {5}},\
  \bibinfo {pages} {9703} (\bibinfo {year} {2011})}}\BibitemShut {NoStop}%
\bibitem [{\citenamefont {Stillinger}\ and\ \citenamefont
  {Weber}(1985)}]{stillinger1985}%
  \BibitemOpen
  \bibfield  {author} {\bibinfo {author} {\bibfnamefont {F.~H.}\ \bibnamefont
  {Stillinger}}\ and\ \bibinfo {author} {\bibfnamefont {T.~A.}\ \bibnamefont
  {Weber}},\ }\bibfield  {title} {\bibinfo {title} {Computer simulation of
  local order in condensed phases of silicon},\ }\href
  {https://doi.org/10.1103/PhysRevB.31.5262} {\textcolor{black}{\bibfield
  {journal} {\bibinfo  {journal} {Phys. Rev. B}\ }\textbf {\bibinfo {volume}
  {31}},\ \bibinfo {pages} {5262} (\bibinfo {year} {1985})}}\BibitemShut
  {NoStop}%
\bibitem [{\citenamefont {Jiang}(2019)}]{jiang2019}%
  \BibitemOpen
  \bibfield  {author} {\bibinfo {author} {\bibfnamefont {J.-W.}\ \bibnamefont
  {Jiang}},\ }\bibfield  {title} {\bibinfo {title} {Misfit strain-induced
  buckling for transition-metal dichalcogenide lateral heterostructures: a
  molecular dynamics study},\ }\href
  {https://doi.org/10.1007/s10338-018-0049-z} {\textcolor{black}{\bibfield
  {journal} {\bibinfo  {journal} {Acta Mech. Solida Sin.}\ }\textbf {\bibinfo
  {volume} {32}},\ \bibinfo {pages} {17} (\bibinfo {year} {2019})}}\BibitemShut
  {NoStop}%
\end{thebibliography}%

\clearpage
\onecolumngrid

%=============================================
%  SUPPLEMENTAL MATERIAL
%=============================================
\appendix

\setcounter{figure}{0} \setcounter{table}{0}
\renewcommand{\thefigure}{S\arabic{figure}}
\renewcommand{\thetable}{S\arabic{table}}
\providecommand{\theHfigure}{}\renewcommand{\theHfigure}{S\arabic{figure}} \providecommand{\theHtable}{}\renewcommand{\theHtable}{S\arabic{table}}

\begin{center}
{\large\textbf{Supplementary Material for}}\\[4pt]
{\large\textbf{fix substrate: any periodic or quasiperiodic landscape for particles in LAMMPS}}\\[10pt]
Andrea Silva$^{1,2}$\\[6pt]
{\small
$^{1}$CNR-IOM, Consiglio Nazionale delle Ricerche -- Istituto Officina dei Materiali, Trieste, Italy\\
$^{2}$SISSA, International School for Advanced Studies, Trieste, Italy
}
\end{center}
\suppressfloats[t]
\vspace{12pt}

\section{Validation details}\label{app:val}
\begin{figure}[h]
\includegraphics[width=\textwidth]{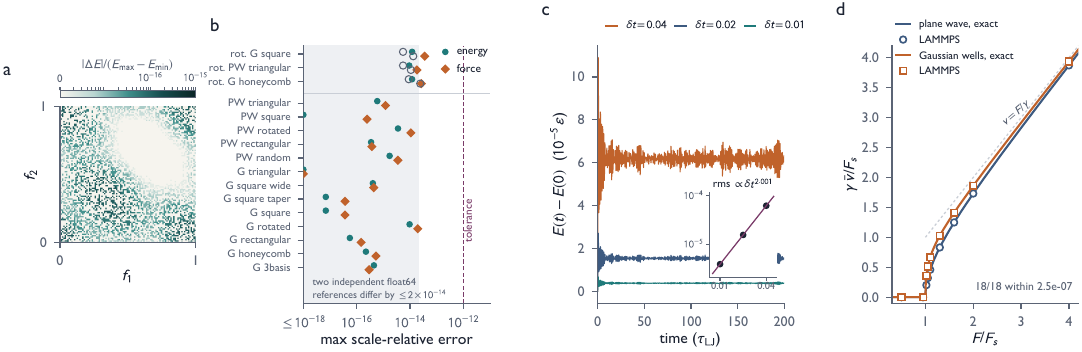}
\caption{Validation.
(a) Energy error of single atoms on a $101\times101$ grid over a cell of the honeycomb wells of Fig.~\ref{fig:forms}(d), against the Python reference (white: zero).
(b) Largest energy and force errors (grid, 401-point line cut, global sums) for the 13 substrates of test T1 (G: Gaussian wells, PW: plane waves); top rows: frame covariance, rotated and shifted copy (filled) and origin shifted by a lattice vector (open); shaded: floor set by two independent references.
(c) $E(t)-E(0)$ in NVE, 780-atom bonded layer on Gaussian wells, $T=10^{-4}$, three time steps; inset: rms vs $\delta t$ (line: slope 2).
(d) Mean velocity $\bar v$ of one overdamped particle ($\gamma=1$) driven by $F$ along a row of minima, plane-wave and Gaussian substrates, $F_s$: largest substrate force; lines: exact $\bar v=1/\int_0^1dx/[F+f(x)]$.}
\label{fig:val}
\end{figure}

\begin{figure}[h]
\centering
\includegraphics[width=0.5\textwidth]{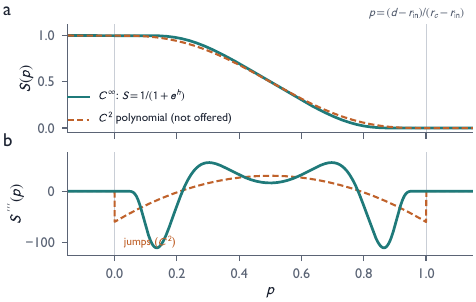}
\caption{Continuity of the taper.
(a) The $C^\infty$ step of Eq.~\eqref{eq:step} and a $C^2$ polynomial step $1-10p^3+15p^4-6p^5$ (not offered by the fix); (b) their third derivatives.}
\label{fig:taper}
\end{figure}

Table~\ref{tab:val} lists the tests of Sec.~\ref{sec:val} with their largest errors, and Fig.~\ref{fig:val} shows the single-atom surfaces, the frame covariance, energy conservation and the driven overdamped mobility; Fig.~\ref{fig:taper} shows the continuity of the taper of Eq.~\eqref{eq:step}.

\emph{Single-atom potential energy surfaces} (T1).
Each point of a $101\times101$ grid is an independent atom, so a single \cmd{run 0} gives the per-atom energies and forces, and a line cut moves one atom through the cell.
The 13 substrates include plane-wave sums (square, rectangular, triangular, five random waves, rotated), Gaussian wells on square, rectangular, triangular and honeycomb lattices, a three-site basis, wide wells ($\sigma$ comparable to the period, many images), a $C^\infty$ taper, and a rotated, shifted lattice in a box where the incommensurability warning must appear.
Figures~\ref{fig:val}(a,b) show that all agree with the reference to $\le2\times10^{-14}$.
The global scalar equals the sum of \cmd{compute pe/atom}, and the warning appears exactly where it should.

\emph{Frame covariance}.
Rotating and shifting 4000 random atoms, $\rr\to R(\theta)\rr+\rr_0$, together with \cmd{angle} $\theta$ and \cmd{origin} $\rr_0$, must leave each $V_i$ unchanged and rotate each $\F_i$; shifting \cmd{origin} by a lattice vector must change nothing.
Both hold to $\le3.6\times10^{-14}$ for honeycomb wells, a triangular plane-wave substrate and tapered square wells [top rows of Fig.~\ref{fig:val}(b)].

\emph{Minimization} (T2).
Bonded layers relaxed with \cmd{cg} and \cmd{fire}: square and triangular layers on matching substrates, the nanohighway cell of Sec.~\ref{sec:apps} (780 atoms) on Gaussian wells and on a sinusoid, and FK chains of 144 atoms.
All 26 runs reach the reference minimum from perturbed starts, to $\le4\times10^{-15}$ in energy.

\emph{Dynamics} (T3).
A single atom oscillating in a well has the analytic period plus the expected anharmonic and Verlet shifts ($+8.2\times10^{-7}$ for the square plane wave, $+1.71\times10^{-5}$ for Gaussian wells).

\emph{Driven overdamped motion} (PT).
Figure~\ref{fig:val}(d) shows one particle pulled by a constant force through a plane-wave or a Gaussian substrate, with \cmd{fix brownian} at zero temperature (first-order Euler, $\gamma=1$).
It stops below the static threshold $F_s$ and slides above it with the exact mean velocity to $\le2.5\times10^{-7}$ after a two-step extrapolation in $\delta t$ (18/18 forces).

\emph{Parallel consistency} (T4) and \emph{robustness} (T5).
On 1, 2 and 4 MPI ranks the per-atom energies and forces of the 10\,201-atom grid are bitwise identical, the global sum differs by $4\times10^{-16}$ (summation order), and seven minimizations reach the same state ($\le1.1\times10^{-14}$ in energy).
T5 checks groups, the per-atom outputs, setup consistency, behaviour at $d=0$, $r_{\rm in}$ and $r_c$, periodic crossings, neighbour settings, zero amplitude, unit systems (\cmd{lj} vs \cmd{metal}), restart, 3D and triclinic boxes (Table~\ref{tab:val}).

The plane-wave part was also checked against stock LAMMPS: \cmd{fix addforce} with atom-style variables encoding the same 2, 5 and 10 waves gives forces equal to $4\times10^{-16}$ of $F_{\max}$ and identical total energies.

\begin{table}[h]\footnotesize
\caption{Validation summary (validation suite of the fix; numbers are maxima over each test).}
\label{tab:val}
\begin{ruledtabular}
\begin{tabular}{@{}lll@{}}
test & what & result\\
\hline
T1 & 13 single-atom surfaces vs reference & $E,F\le2\times10^{-14}$\\
cov. & rotation + shift; lattice translation & $\le3.6\times10^{-14}$\\
T2 & 26 minimizations (\cmd{cg}, \cmd{fire}) & $\Delta E/E\le4\times10^{-15}$\\
T3 & oscillation period; NVE energy error & analytic shifts; $\propto\delta t^{2.001}$\\
PT & overdamped mobility, 18 forces & $\le2.5\times10^{-7}$\\
T4 & 1/2/4 ranks: grid; 7 minimizations & bitwise; $\le1.1\times10^{-14}$\\
T5 & 14 robustness checks (incl.\ restart, 3D) & all pass\\
addforce & same plane waves via variables & $F$ to $4\times10^{-16}$\\
\end{tabular}
\end{ruledtabular}
\end{table}

\begin{figure}[h]
\centering
\includegraphics[width=0.6\textwidth]{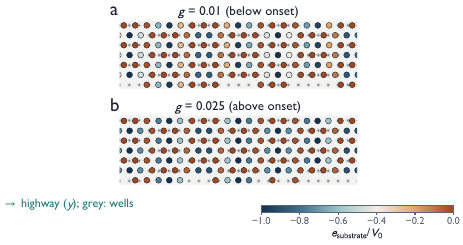}
\caption{The nanohighway in real space: $6\,b\times24\,b$ window of the relaxed S209 approximant (periodic cell $6\,b\times209\,b$, highway horizontal) at (a) $g=0.01$ and (b) $g=0.025$.
Grey scale: substrate potential $V$ (dark: wells); atoms coloured by \cmd{f\_ID[1]}$/V_0$.}
\label{fig:highway}
\end{figure}

\section{MoS$_2$ flakes on graphene}\label{app:mos2}
\begin{figure*}[h]
\centering
\includegraphics[width=\textwidth]{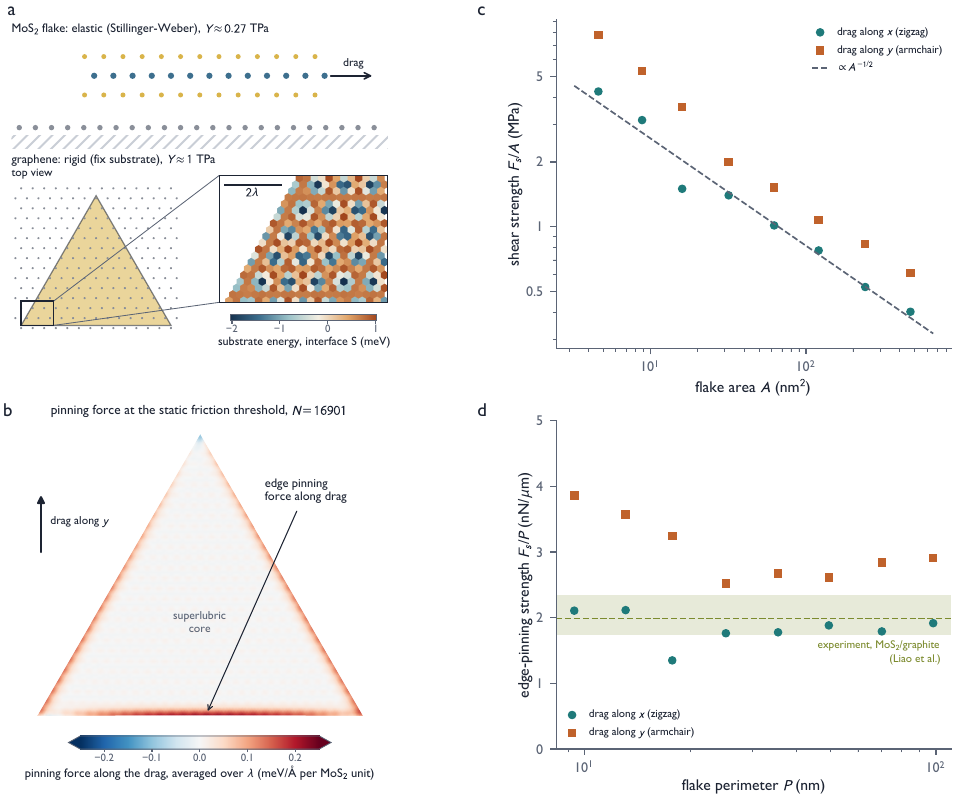}
\caption{Aligned MoS$_2$ flakes on rigid graphene.
(a) Sketch: elastic Stillinger-Weber MoS$_2$ flake (S yellow, Mo blue) on rigid graphene, side and top view; inset: corner of the largest flake ($N=16\,901$), Voronoi cells of the interface S atoms coloured by their substrate energy (edge cells omitted), bar: two moir\'e periods $\lambda$.
(b) Pinning force along the drag at the static friction threshold, drag along $y$, largest flake: per-atom substrate force averaged with a Gaussian of width $\lambda/2$.
(c) Shear strength $F_s/A$ vs flake area, drags along $x$ and $y$; dashed: $A^{-1/2}$.
(d) Edge-pinning strength $F_s/P$ vs flake perimeter; band: experiment on MoS$_2$/graphite~\cite{liao2022}.}
\label{fig:mos2}
\end{figure*}

Graphene is about four times stiffer than monolayer MoS$_2$ (Young moduli of about 1 and 0.27\,TPa~\cite{lee2008,bertolazzi2011}), so we treat it as a rigid substrate and the MoS$_2$ flake as the only elastic body, as sketched in \cref{fig:mos2}(a).
The flake is described by the Stillinger-Weber potential~\cite{stillinger1985} of Ref.~\cite{jiang2019} (\cmd{pair\_style sw/mod}), which gives $a_M=3.12$\,\AA.
The Lennard-Jones coupling between MoS$_2$ and graphene of Refs.~\cite{silva2020,liao2022}, summed over a rigid graphene sheet ($a_g=2.46$\,\AA) at the equilibrium height, is fitted by style \cmd{triangular} with $b=a_g$, one fix per atomic plane.
The interface S plane carries almost all the corrugation ($V_0=3.1$\,meV, against 0.08\,meV for Mo and 0.02\,meV for the top S plane), with a residual of 1\% of the fit.
The aligned heterostructure forms a moir\'e of period $\lambda=a_M a_g/(a_M-a_g)\approx12$\,\AA, shown in the inset of \cref{fig:mos2}(a).

Triangular flakes with S-terminated zigzag edges, as in the experiments of Ref.~\cite{liao2022}, of 181--16\,901 atoms were dragged quasi-statically by a tether on the centre of mass along $x$ (zigzag) and $y$ (armchair), and relaxed at every step.
\Cref{fig:mos2}(c) shows that the shear strength $F_s/A$ decays as $A^{-1/2}$, and \cref{fig:mos2}(d) that the edge-pinning strength $F_s/P$ is constant, the two signatures of edge pinning reported in Figs.~3 and 4(c) of Ref.~\cite{liao2022}.
Along $x$, the edge-pinning strength agrees with the measured value for MoS$_2$ on graphite, although our flakes are static and at zero temperature.
\Cref{fig:mos2}(b) shows where the pinning force sits at the static friction threshold: averaged over a moir\'e period, it vanishes in the interior of the flake and is concentrated on the edges facing away from the drag.

\end{document}